\RequirePackage[fleqn]{amsmath}
\documentclass[12pt]{iopart}

\usepackage{amssymb}
\usepackage{graphicx}
\usepackage{bm}
\usepackage{color}
\usepackage[colorlinks=true,linkcolor=blue,citecolor=red]{hyperref}%
\usepackage{cite}

\newcommand{\erfc}{\operatorname{erfc}}
\newcommand{\erfcx}{\operatorname{erfcx}}
\newcommand{\dd}{\mathrm{d}}

\def\E{\mathbb{E}}
\def\P{\mathbb{P}}
\def\R{\mathbb{R}}
\def\J{\mathcal{J}}
\def\K{\mathcal{K}}
\def\L{\mathcal{L}}
\def\N{\mathcal{N}}
\def\pa{\partial\Omega}

\def\x{\bm{x}}
\def\y{\bm{y}}

\def\bq{\bar{q}}

\begin{document}

\title{Coupling diffusing particles through surface encounters}
\author{Denis S. Grebenkov}

\address{Laboratoire de Physique de la Mati\`ere Condens\'ee, 
CNRS -- Ecole Polytechnique, Institut Polytechnique de Paris, 91120 Palaiseau, France}

\ead{denis.grebenkov@polytechnique.edu}

\begin{abstract}
We study the population dynamics of independently diffusing particles
that are coupled through surface reactions.  In our model, the surface
reactivity changes with the total boundary local time accumulated by
all particles on that surface.  Each surface reaction removes one
particle, while its past contribution to the exposure continues to
influence subsequent reactions.  This shared exposure couples
particles even in a dilute system.  For a finite population, we
express the reaction flux through exact recursion equations built from
single-particle encounter statistics.  We then focus on the
large-population limit.  In a bounded domain, rescaling the collective
exposure by the initial number of particles yields a deterministic
mean-field description.  Depending on the reactivity law, uptake can
remain incomplete or proceed to completion with power-law or
exponential decay of the reaction flux.  In contrast, in an exterior
domain at fixed particle density, exposure fluctuations persist even
in the thermodynamic limit.  If the integrated reactivity is finite,
we show that the total number of reactions in the infinite bath has a
Poisson distribution.  Moreover, we analyze a model in which the
reactivity switches between two values at a prescribed exposure.  To
resolve the transient dynamics, we derive an exact closed-form
representation of the time-dependent flux in terms of the
single-particle heat kernel and reduce it to a time convolution for a
spherical obstacle.  This model elucidates the effects of delayed
activation or passivation of the reactive surface on the population
dynamics and the reaction flux.
\end{abstract}


\maketitle

\section{Introduction}
\label{sec:intro}

Diffusion-controlled reactions arise in settings ranging from
molecules binding to cell-surface receptors to reactants reaching
catalytic interfaces.  Their kinetics depend on how particles explore
their surroundings and encounter reactive surfaces, motivating an
extensive literature on first-passage times, repeated encounters, and
partial absorption
\cite{Ben-Avraham,Redner,Krapivsky,Schuss,Metzler,Lindenberg,Grebenkov}.
In the standard framework, the surface has a prescribed constant
reactivity, and each particle can be treated independently in a dilute
system
\cite{Wilemski73,Calef83,Berg85,Rice85,Holcman13,Bressloff13,Benichou14,Grebenkov23g}.  
The macroscopic reaction rate and, more generally, the population
dynamics of such a many-particle system can be fully described in
terms of single-particle dynamics.  The respective roles of the
diffusive dynamics, surface reactivity and geometric confinement have
been thoroughly investigated
\cite{Condamin07,Condamin07b,Benichou10,Bray13,Grebenkov16,Galanti16,Godec16,Lanoiselee18,Grebenkov18,Levernier19,Guerin21}.
In particular, the extreme first-passage statistics can be accessed
through the short-time asymptotic analysis of the survival probability
\cite{Weiss83,Schuss19,Lawley20a,Lawley20b,Grebenkov20a,Madrid20,Lawley21,Grebenkov25a,Baravi25,Grebenkov26a}.
The description of reaction events becomes much more challenging for
interacting particles
\cite{Nicolis01,Benichou15,Agranov16,Agranov17,Agranov18,Shin19,Bressloff24}.

However, in some biological and industrial systems, exposure to
reactants can alter the surface itself, for example by depleting
reactive sites or activating an initially inactive interface.  For a
single particle, the dramatic effects of variable surface reactivity
on its first-reaction times and binding kinetics have been recently
investigated \cite{Grebenkov23a,Grebenkov26b}.  An extension of this
problem to a many-particle system raises a fundamental
statistical-physics question: how can independently diffusing
particles influence one another's reaction kinetics through a shared
surface?  We address this question with a model in which the surface
reactivity depends on the total boundary local time accumulated by all
particles.  Each particle's encounters thus modify the reactivity
experienced by others, providing an intricate mechanism for collective
reaction kinetics without direct interactions between particles.

The paper is organized as follows.  In Sec. \ref{sec:model}, we
present the model, describe the reaction mechanism, and explain the
induced indirect coupling between diffusing particles.  Section
\ref{sec:general} presents a general solution for a finite population
of $N$ particles.  This solution is built on recursive equations that
account for variable surface reactivity and express the total reaction
flux of the many-particle system in terms of the single-particle
encounter propagator.  Despite its exact analytic form, a practical
implementation of this solution remains challenging, especially for
large $N$.  For this reason, we then focus on the large-$N$ asymptotic
limit.  Section \ref{sec:bounded} deals with bounded domains, for
which rescaling of the collective exposure by $N$ leads to a
deterministic mean-field description.  We illustrate how surface
reactivity coupling changes the reaction flux.  In turn,
Sec. \ref{sec:exterior} treats the same problem for the exterior of a
compact set.  At any fixed time, only finitely many particles can
reach the reactive surface, even in an infinite bath at fixed particle
density.  Fluctuations in the collective exposure therefore persist in
the thermodynamic limit.  We show how the variable reactivity controls
the limiting distribution of the number of reacted particles.
Moreover, in a particular model of switching reactivity, we determine
the transient behavior of the reaction flux, thus revealing the effect
of activation or passivation onto the population dynamics.  Section
\ref{sec:conclusion} summarizes our findings.

\section{Model}
\label{sec:model}

We consider diffusion in a homogeneous environment $\Omega\subset
\R^d$, which can be either a  connected bounded domain or the
connected exterior of a compact obstacle.  The smooth boundary $\pa$
is reflecting, except for a reactive patch $\Gamma \subset \pa$.
Initially $N$ particles start at prescribed positions $x_1, \ldots,
x_N \in \Omega$ and undergo independent reflected diffusion with
constant diffusivity $D > 0$, accumulating their boundary local times
$\ell_i(t)$ on $\Gamma$.  Each $\ell_i(t)$ is a nondecreasing
stochastic process (with $\ell_i(0) = 0$) that increases only when the
$i$-th particle is on $\Gamma$ \cite{Levy,Ito,Freidlin}.
Qualitatively, $\ell_i(t)$ can be understood as a rescaled number of
encounters of the $i$-th particle with $\Gamma$ up to time $t$ or,
equivalently, as its residence time in a thin layer of width
$\varepsilon$ adjacent to $\Gamma$, rescaled by the width
$\varepsilon$:
\begin{equation}  \label{eq:ell_def}
\ell_i(t) = \lim\limits_{\varepsilon\to 0} \frac{D}{\varepsilon} \int\limits_0^t dt' \, 1_{|\bm{X}_i(t') - \Gamma|<\varepsilon} \,,
\end{equation}
where $\bm{X}_i(t')$ is the position of the $i$-th particle at time
$t'$ (see \cite{Grebenkov19a,Grebenkov21a} for details).  According to
this definition, the boundary local time $\ell_i(t)$ has units of
length, despite its name.  Even though conventional descriptions of
diffusion-controlled reactions and related first-reaction times
usually ignore the boundary local time, this concept is mandatory for
a rigorous probabilistic construction of reflection diffusion and
surface reactions.  In particular, the boundary local time will play
the central role in our model.

We introduce the collective reaction mechanism by assuming that the
reactivity of $\Gamma$ depends on its collective exposure $L_t$ to
encounters with all particles in the system:
\begin{equation}  \label{eq:clock}
L_t = \sum\limits_{i=1}^N \ell_i(\min(t,\tau_i)),
\end{equation}
where $\tau_i$ is the first-reaction time of the $i$-th particle.  We
postulate that the reactivity of $\Gamma$ varies according to a
prescribed nonnegative, locally integrable function $\kappa(L)$.
While particle $i$ is at the reactive boundary, an increment
$d\ell_i(t)$ of its boundary local time produces a reaction event with
conditional probability $\kappa(L_t) d\ell_i(t)/D$ to first order.
Whatever the physical, chemical or biological origin of this reaction
event, the reacted particle is removed from the system.  After its
removal at random time $\tau_i$, its contribution to the exposure
$L_t$ remains unchanged: $\ell_i(\min(t,\tau_i)) = \ell_i(\tau_i)$ for
all $t > \tau_i$.  Thus the particle's past exposure remains in $L_t$,
while its removal prevents any further contribution from that
particle.  Even though all particles diffuse independently, their
reaction mechanisms are coupled through the exposure-dependent
reactivity $\kappa(L_t)$.  In other words, the reaction time of one
particle can be significantly affected by the other particles and
their encounters with $\Gamma$.  This is the central feature of our
model.

\begin{figure}
\begin{center}
\includegraphics[width=0.6\columnwidth]{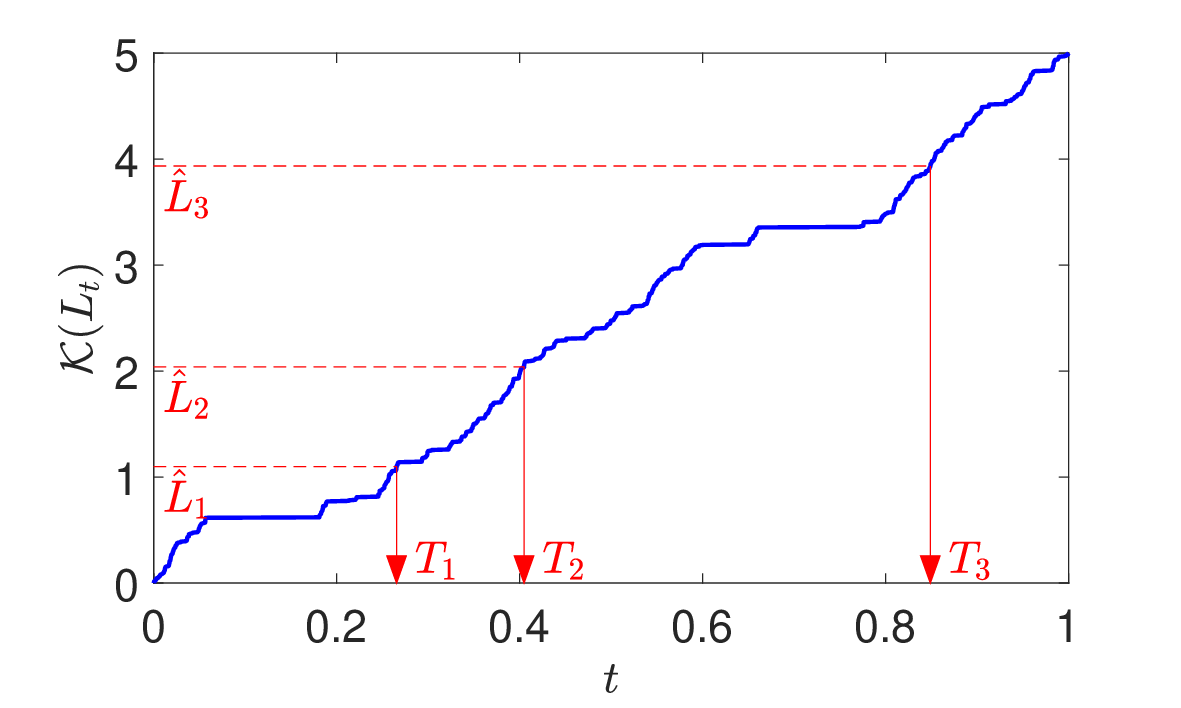} 
\end{center}
\caption{
Schematic of a stochastic process $\K(L_t)$ and its successive random
thresholds $\hat{L}_1, \hat{L}_2, \ldots$ that determine the reaction
times $T_1, T_2,\ldots$.}
\label{fig:scheme}
\end{figure}

This collective reaction mechanism results in the following population
dynamics.  We define the integrated reactivity up to exposure $L$ by
\begin{equation}
\K(L) = \frac{1}{D} \int\limits_0^L d\ell \, \kappa(\ell), 
\end{equation}
and consider the nondecreasing stochastic process $\K(L_t)$.  The
increment $dL_t$ in collective exposure is the sum of the
boundary-local-time increments of the particles still present.  Adding
the corresponding individual reaction probabilities gives, to first
order, the probability of a reaction during this increment:
$\kappa(L_t) \,dL_t/D = d \K(L_t)$.  Thus, conditional on the
reflected trajectories and on the current exposure $L_0$, the
probability that no particle reacts while the exposure increases from
$L_0$ to $L$ is
\begin{equation*}
\prod\limits_{L_0\to L} e^{-d \K(L_t)} = \exp\left[-\int\limits_{L_0}^L d\K(L_t)\right] = \exp[-(\K(L)-\K(L_0))],
\end{equation*}
where the left-hand side is a formal representation of the continuous
limit of a product of no-reaction probabilities.  Equivalently,
instead of performing a sequence of Bernoulli trials over each
exposure increment $dL_t$ with the reaction probability $d\K(L_t)$,
one can draw a unit-mean exponential variable $\xi$ and trigger the
next reaction when $\K(L_t)-\K(L_0)$ reaches $\xi$.  At that instant,
the particle whose boundary local time produces the crossing is
removed.  More generally, let $\xi_1, \xi_2, \ldots ,\xi_N$ be
independent exponentially distributed random variables with mean $1$.
Then the $n$-th reaction occurs when $\K(L_t)$ reaches the random
reaction threshold $\hat{L}_n = \xi_1 + \ldots + \xi_n$
(Fig. \ref{fig:scheme}):
\begin{equation}
T_n = \inf\{ t \geq 0~:~ \K(L_t) \geq \hat{L}_n \}.
\end{equation}
Let us denote by $\N_t$ the number of reacted particles by time $t$:
\begin{equation}
\N_t = \sum\limits_{n=1}^N 1_{T_n \leq t} = \sum\limits_{n=1}^N 1_{\hat{L}_n \leq \K(L_t)} .  
\end{equation}
Successive reactions are thus the events of a unit-rate Poisson
process stopped at $\K(L_t)$ so that
\begin{equation}  \label{eq:uptake}
\E\{\N_t\} = \E\{ \K(L_t)\} .
\end{equation}
Indeed, given the history up to time $t'$, the conditional mean
increment of the reaction count is $\kappa(L_{t'})\,dL_{t'}/D = d
\K(L_{t'})$.  Integrating from $0$ to $t$ and taking the expectation
gives Eq. (\ref{eq:uptake}).  As a consequence, the reaction flux onto
$\Gamma$ is
\begin{equation}
J_N(t) = \frac{d}{dt} \E \{\N_t\} .
\end{equation}

We aim at understanding how coupling through the exposure-dependent
reactivity $\kappa(L_t)$ affects the diffusion-reaction dynamics, in
particular, the number of reacted particles $\N_t$ and the reaction
flux $J_N(t)$.  In Sec. \ref{sec:general}, we provide a general though
formal solution of this $N$-body problem.

\section{General formal solution}
\label{sec:general}

For a reactive patch $\Gamma$ with constant reactivity $qD \geq 0$,
the single-particle dynamics is conventionally described by the Robin
heat kernel $G_q(y,t|x)$.  For any fixed starting point $x\in \Omega$,
$G_q(y,t|x)$ solves the diffusion equation:
\begin{subequations}  \label{eq:Gq_diff}
\begin{align}
\partial_t G_q(y,t|x) & = D\Delta G_q(y,t|x) \quad \textrm{in }\Omega,   \qquad G_q(y,0|x) = \delta(x-y), \\  \label{eq:Gq_BC}
\partial_n G_q(y,t|x) + q G_q(y,t|x) & = 0 \quad \textrm{on }\Gamma,
\qquad  \partial_n G_q(y,t|x) = 0 \quad \textrm{on }\pa\setminus \Gamma,
\end{align}
\end{subequations}
where $\Delta$ is the Laplace operator acting on $y$, $\partial_n$ is
the normal derivative directed outward from $\Omega$, and
$\delta(x-y)$ is the Dirac distribution.  The mixed Robin-Neumann
boundary conditions (\ref{eq:Gq_BC}) account for partial reactions on
$\Gamma$ and reflections on $\pa\setminus\Gamma$.  In the limit $q\to
\infty$, one gets the heat kernel $G_\infty(y,t|x)$ with immediate
absorption on $\Gamma$ and reflection on $\pa\setminus\Gamma$.

However, this conventional tool is not suitable for dealing with
exposure-dependent reactivity $\kappa(L)$.  For this purpose, we
employ the encounter-based approach \cite{Grebenkov20}, which relies
on the encounter propagator $P(y,\ell,t|x)$, i.e., the joint
probability density of position $y$ and boundary local time $\ell$,
accumulated on $\Gamma$, by time $t$, for a single particle started
from $x$ at time $0$.  This propagator is related to the heat kernel
$G_q(y,t|x)$ via the Laplace transform with respect to $\ell$:
\begin{equation}  \label{eq:P1_Gq}
\int\limits_0^\infty d\ell \, e^{-q\ell}\, P(y,\ell,t|x) = G_q(y,t|x).
\end{equation}
Note that the encounter propagator includes an atom at $\ell = 0$,
represented as $G_\infty(y,t|x) \delta(\ell)$, that accounts for the
trajectories from $x$ to $y$ that do not hit $\Gamma$ until time $t$.

To compute the total flux $J_N(t)$ from the initial configuration with
$N$ particles, we consider an intermediate state at time $t_0$, in
which $m$ particles are located at positions $\x = (x_1,\ldots,x_m)$
with the collective exposure $L_0$.
Starting from the state $(\x,L_0)$, let $P_m(\y,L,t|\x,L_0,t_0)$ be
the joint probability density of the positions $\y = (y_1,\ldots,y_m)$
and the exposure increment $L$ after an elapsed time $t$ (i.e., at
$t+t_0$) for $m$ independent, fully reflected particles.  Given the
current positions $\x$, this reference propagator depends on the
elapsed time $t$ but is independent of $t_0$ and of the previously
accumulated exposure $L_0$.  In fact, one can express it in terms of
single-particle propagators:
\begin{align} \nonumber
P_m(\y,L,t|\x,L_0,t_0) &= \int\limits_0^\infty d\ell_1\, P(y_1,\ell_1,t|x_1) \cdots 
 \int\limits_0^\infty d\ell_m \, P(y_m,\ell_m,t|x_m) \\   \label{eq:Pm1}
& \times \delta(\ell_1 + \cdots + \ell_m -L) .
\end{align}
Using Eq. (\ref{eq:P1_Gq}), one gets another representation via the
inverse Laplace transform with respect to $q$:
\begin{equation}  \label{eq:Pm2}
P_m(\y,L,t|\x,L_0,t_0) = \L^{-1}_{q\to L} \left\{ \prod\limits_{i=1}^m G_q(y_i,t|x_i) \right\}.
\end{equation}
Multiplying by the probability $e^{-\K(L_0+L)+\K(L_0)}$ of no reaction
along reflected trajectories that supply an exposure increment $L$, we
get the propagator up to the next reaction:
\begin{equation} \label{eq:Qm_def}
Q_m(\y,L,t|\x,L_0,t_0) = e^{- \K(L_0+L)+\K(L_0)}\, P_m(\y,L,t|\x,L_0,t_0).
\end{equation}
The propagator $Q_m$ is the joint density of $\y$ and $L$ at elapsed
time $t$, restricted to realizations in which no reaction has occurred
during this time interval.  While the integral of $P_m$ over $\y$ and
$L$ is $1$, that of $Q_m$ gives the probability of no reaction up to
time $t$.

Suppose that the next reaction occurs for the particle $i$.  The
reaction flux at $s\in\Gamma$ is the boundary trace $Q_m|_{y_i=s}$
multiplied by the current reactivity $\kappa(L+L_0)$.  Integrating
over the reaction location $s$ gives the joint density $H_{m,i}$ of
the survivor positions $\bar{\y}_i = (y_1,\ldots,
y_{i-1},y_{i+1},\ldots y_m)$, the exposure increment $L$, and the next
reaction time $t$, for events in which particle $i$ reacts next:
\begin{equation}  \label{eq:Hmi}
H_{m,i}(\bar{\y}_i, L, t | \x, L_0, t_0) = \int\limits_\Gamma ds \, \kappa(L+L_0)\, Q_m\big|_{y_i=s} .
\end{equation}
Denoting by $\J_m$ the flux at time $t+t_0$ from the state $(\x,L_0)$
at time $t_0$, we have
\begin{align}
& \J_m(t|\x,L_0,t_0)  ={} \sum\limits_{i=1}^m\int\limits_0^\infty dL
\int\limits_{\Omega^{m-1}} d\bar{\y}_i\, H_{m,i}(\bar{\y}_i,L ,t |\x,L_0,t_0) \nonumber\\
& + \sum\limits_{i=1}^m \int\limits_0^t dt' \int\limits_0^\infty dL
\int\limits_{\Omega^{m-1}} d\bar{\y}_i\, H_{m,i}(\bar{\y}_i,L, t'| \x,L_0,t_0)
\J_{m-1}(t-t' |\bar{\y}_i, L+L_0,t_0+t'),      \label{eq:recursion}
\end{align}
with $\J_0=0$.  The first term represents the event when the next
reaction occurs at time $t$: integrating $H_{m,i}(\bar{\y}_i, L, t|
\x,L_0,t_0)$ over the survivor positions $\bar{\y}_i$ and exposure
increment $L$ and summing over $i$ gives the density of this
first-reaction time.  In turn, the second term accounts for the event
when the first reaction occurs earlier, at time $t' \in (0,t)$,
elapsed from $t_0$.  The factor $H_{m,i}(\bar{\y}_i,L ,t'|\x,L_0,t_0)$
gives the density of that event and of the state it leaves behind.
From that state, the $m-1$ survivors contribute a flux at elapsed time
$t-t'$, with initial positions $\bar{\y}_i$ and inherited exposure
$L+L_0$.  Integrating over $t'$ and the state left by the first
reaction averages this flux over all possible first-reaction events.

Substituting Eqs. (\ref{eq:Qm_def}, \ref{eq:Hmi}) into
Eq. (\ref{eq:recursion}) yields
\begin{align} \nonumber
& \J_m(t|\x,L_0,t_0)  ={} \int\limits_0^\infty dL \, \kappa(L+L_0)\, e^{-\K(L+L_0)+\K(L_0)}  \\ \nonumber
& \qquad  \times \sum\limits_{i=1}^m \int\limits_{\Omega^{m-1}} d\bar{\y}_i\, 
\int\limits_{\Gamma} dy_i \, P_{m}(\y,L ,t |\x,L_0,t_0)   \\  \nonumber
& \qquad + \sum\limits_{i=1}^m \int\limits_0^t dt' \int\limits_0^\infty dL \, \kappa(L+L_0)\, e^{-\K(L+L_0)+\K(L_0)}  \\ 
& \qquad  \times \int\limits_{\Omega^{m-1}} d\bar{\y}_i\, \int\limits_{\Gamma} dy_i\, P_{m}(\y,L, t'| \x,L_0,t_0)
\, \J_{m-1}(t-t' |\bar{\y}_i, L+L_0,t_0+t').
\label{eq:recursion2}
\end{align}
This is an exact renewal-type relation that allows one to construct
the fluxes $\J_1, \J_2, \cdots, \J_N$ recursively, up to the desired
flux $J_N(t) = \J_N(t|\x,0,0)$.  According to Eqs. (\ref{eq:Pm1},
\ref{eq:Pm2}), the joint propagators $P_m$ are given in terms of the
encounter propagator $P(y,\ell,t|x)$ or the heat kernel $G_q(y,t|x)$
of the single particle.  In this way, the reaction flux $J_N(t)$ for
the population of $N$ particles is formally expressed in terms of
diffusion-reaction dynamics of a single particle.

\subsection{Single particle}

For a single particle in the population ($N = 1$),
Eq. (\ref{eq:recursion2}) reduces to
\begin{equation*}
J_1(t|x_1,0,0)  = \int\limits_0^\infty d\ell \, \kappa(\ell)\, e^{-\K(\ell)} \int\limits_{\Gamma} dy_1 \, P(y_1,\ell ,t |x_1), 
\end{equation*}
where we set $L_0 = 0$ at the initial state at $t_0 = 0$, and replaced
the integration variable $L$ by $\ell$ for convenience.  As discussed
in \cite{Grebenkov20}, the integral of the encounter propagator over
$\Gamma$ gives the probability density $U(\ell,t|x)$ of the
first-crossing time of a fixed threshold $\ell > 0$ by the boundary
local time $\ell_1(t)$ of a single particle:
\begin{equation}  \label{eq:U_def}
U(\ell,t|x) = D \int\limits_{\Gamma} dy \, P(y,\ell,t|x).
\end{equation}
As a consequence, we recover the representation
\begin{equation}
J_1(t) = \int\limits_0^\infty d\ell  \, \psi(\ell) \, U(\ell,t|x_1) = \E\{ U(\hat{\ell},t|x_1)\} ,
\end{equation}
where $\psi(\ell) = \kappa(\ell) e^{-\K(\ell)}/D$ can be interpreted
as the probability density of a random reaction threshold $\hat{\ell}$
associated with the encounter-dependent reactivity $\kappa(\ell)$.
Note that if $\K(\infty) < \infty$, the integral of this density is
$1-e^{-\K(\infty)} < 1$, and the remaining probability
$e^{-\K(\infty)}$ corresponds to an infinite threshold.  The mean
uptake then reads
\begin{equation}   \label{eq:Nt_one}
\E\{\N_t\} = \int\limits_0^t dt' \, J_1(t') =  1 - \P_{x_1}\{ \ell_1(t) < \hat{\ell}\} 
= 1 - \E_{x_1}\{ e^{-\K(\ell_1(t))}\} ,
\end{equation}
where we used that $U(\ell,t|x_1) = -\partial_t \P_{x_1}\{
\ell_1(t) < \ell\}$ for $\ell > 0$ (see \cite{Grebenkov20} for more
details).  Since $L_t = \ell_1(\min(t,\tau_1))$, Eq. (\ref{eq:Nt_one})
could alternatively be derived directly from Eq. (\ref{eq:uptake}):
\begin{align*}
\E\{\N_t\} & =  \E\{ \K(\ell_1(\min(t,\tau_1))) \} = \E\bigl\{ \K(\ell_1(t)) 1_{t<\tau_1} + \K(\ell_1(\tau_1)) 1_{t>\tau_1} \bigr\} \\
& = \E\bigl\{ \K(\ell_1(t)) 1_{\ell_1(t) <\hat{\ell}} + \K(\hat{\ell}) 1_{\ell_1(t) > \hat{\ell}} \bigr\} \\
& = \E\biggl\{ \K(\ell_1(t)) e^{-\K(\ell_1(t))} + \int\limits_0^{\ell_1(t)} d\ell \, \K(\ell)\, (-\partial_\ell e^{-\K(\ell)}) \biggr\} \\
& = \E\biggl\{ \int\limits_0^{\ell_1(t)} d\ell \, \underbrace{(\partial_\ell \K(\ell))\, e^{-\K(\ell)}}_{- \partial_\ell e^{-\K(\ell)}} \biggr\}
= 1 - \E\bigl\{ e^{-\K(\ell_1(t))} \bigr\} .
\end{align*}

In the particular case of constant reactivity, $\kappa(\ell) = qD$,
one gets $\psi(\ell) = q e^{-q\ell}$ and thus recovers the
conventional flux from a single particle:
\begin{align} \nonumber
J_q(t|x_1) & = \int\limits_0^\infty d\ell  \, q e^{-q\ell} \, D \int\limits_{\Gamma} dy \, P(y,\ell,t|x_1)
 = qD \int\limits_{\Gamma} dy \, G_q(y,t|x_1) \\   \label{eq:Jq_def}
& = \int\limits_{\Gamma} dy \, (-D\partial_n G_q(y,t|x_1)).
\end{align}
This is also the probability density of the first-reaction time of
that particle.  In turn, integrating the diffusion equation in
Eqs. (\ref{eq:Gq_diff}) over $y\in \Omega$ and using the divergence
theorem, we have
\begin{equation*}
\partial_t S_q = \int\limits_{\Omega} dy \, D\Delta G_q = \int\limits_{\Gamma} dy \, D \partial_n G_q 
= - qD\int\limits_{\Gamma} dy \, G_q ,
\end{equation*}
so that $J_q(t|x_1) = - \partial_t S_q(t|x_1)$, where
\begin{equation}  \label{eq:Sq_def}
S_q(t|x_1) = \int\limits_{\Omega} dy \, G_q(y,t|x_1) 
\end{equation}
is the survival probability.  Moreover, Eq. (\ref{eq:Nt_one}) reads
$\E\{\N_t\} = 1 - \E_{x_1}\{ e^{-q\ell_1(t)}\}$, implying $\E_{x_1}\{
e^{-q\ell_1(t)}\} = S_q(t|x_1)$, as expected \cite{Grebenkov20}.

\subsection{Many particles at constant reactivity}

In a general setting, the analysis of the flux $J_N(t)$ for arbitrary
$N$ is a challenging problem.  In fact, even though the recursive
relation (\ref{eq:recursion2}) gives access $J_N(t)$ for any
population, its analysis and implementation for arbitrary $\kappa(L)$
are intricate even for moderate $N$.

When the reactivity $\kappa(L)$ is constant, $\kappa(L) = qD$, the
$i$-th particle at each encounter with $\Gamma$ has the conditional
reaction probability $q d\ell_i(t)$, to first order, independently of
the other particles.  The reaction mechanisms are thus decoupled, and
the total flux onto $\Gamma$ is the sum of individual fluxes:
\begin{equation} \label{eq:J_additive}
J_N(t) = \sum\limits_{i=1}^N J_q(t|x_i).
\end{equation}
In \ref{sec:Aconstant}, we show how the general solution
(\ref{eq:recursion2}) is reduced to this additive form.  The case of
constant reactivity will be considered as a benchmark to reveal the
effects of surface reactivity coupling.

\section{Large populations in a bounded domain}
\label{sec:bounded}

In this section, we aim at deriving an approximate asymptotic solution
in the large-$N$ limit.  We consider $N$ particles whose initial
positions are sampled independently and uniformly in a bounded domain
$\Omega$.  In the limit $N\to \infty$, more and more particles
contribute to the collective exposure $L_t$, so that $L_t\to \infty$
for any fixed $t > 0$.  If the reactivity $\kappa(L)$ has a finite
limit $\kappa(\infty)$, then the limiting system for $N\to \infty$
would correspond to a bath of diffusing particles in contact with the
reactive surface $\Gamma$ of constant reactivity $\kappa(\infty)$.  To
retain the dependence on exposure in the large-$N$ description, we
introduce the exposure per initial particle: $\Lambda_N(t) = L_t/N$.
Here, we perform rescaling by the initial population size $N$ because
$L_t$ retains the contributions of all particles, even those that have
already reacted.  Accordingly, we assume that the reactivity
$\kappa_N(L)$ in the system with $N$ particles is rescaled,
$\kappa_N(L) = \widehat{\kappa}(L/N)$, so that all surviving particles
experience the random reactivity $\widehat{\kappa}(\Lambda_N(t))$.

\subsection{Mean-field description}
\label{sec:mean-field}

Since $\Lambda_N(t)$ averages the contributions of boundary local
times of $N$ particles, we expect a law-of-large-numbers effect to
suppress its fluctuations as $N\to\infty$, despite correlations
induced by the shared reactivity.  To derive the mean-field equations,
we thus assume that $\Lambda_N(t)$ converges to a deterministic
function $\Lambda(t)$ as $N\to\infty$.  A representative particle then
reacts on $\Gamma$ with the time-dependent reactivity
$\widehat{\kappa}(\Lambda(t))$.

In the limit $N\to \infty$, it is convenient to describe the
population of particles by their density (or concentration).  Let
$c(x,t)$ be the density of surviving particles, which satisfies the
diffusion equation:
\begin{subequations}  \label{eq:v_problem}
\begin{align}  \label{eq:v_diff}
\partial_t c(x,t)   & = D\Delta c(x,t), \quad x\in\Omega,  \qquad c(x,0) = \frac{1}{|\Omega|} \,, \\  \label{eq:v_Robin}
-D\partial_n c(x,t) & = \widehat{\kappa}(\Lambda(t))\, c(x,t) , \quad  x\in\Gamma,
\qquad \partial_n c(x,t) = 0, \quad x\in  \partial\Omega\setminus\Gamma,
\end{align}
where the time-dependent reactivity $\widehat{\kappa}(\Lambda(t))$
enters through the Robin boundary condition.  The unusual feature of
this description is that the surviving population depends on the
unknown exposure $\Lambda(t)$, whose growth is controlled by $c(x,t)$
itself.
To determine $\Lambda(t)$, we use the definition (\ref{eq:ell_def}) of
the boundary local time.  At time $t$, the fraction of the initial
population that survives and occupies a thin layer of width
$\varepsilon$ next to $\Gamma$ is $\varepsilon \int_\Gamma dx \,
c(x,t) + o(\varepsilon)$.  Hence the exposure per initial particle
satisfies
\begin{equation}  \label{eq:v_Lambda}
\Lambda'(t) = D\int\limits_\Gamma dx \, c(x,t),    \qquad \Lambda(0)=0,
\end{equation}
\end{subequations}
where prime denotes time derivative.  This equation couples the
diffusive dynamics represented by $c(x,t)$, to the growth of
$\Lambda(t)$; in fact, the surviving density determines how fast the
exposure grows, and the accumulated exposure determines the subsequent
reactivity.  The self-consistent mean-field description
(\ref{eq:v_problem}) is one of the main results of this section.

Integrating the mean-field diffusion equation (\ref{eq:v_diff}) over
$\Omega$ yields
\begin{align*}
\partial_t \int\limits_{\Omega} dx \, c(x,t) & = \int\limits_{\Omega} dx \, D \Delta c(x,t) = \int\limits_{\Gamma} dx \, D\partial_n c(x,t)
= - \widehat{\kappa}(\Lambda(t)) \int\limits_{\Gamma} dx \, c(x,t) \\
& = - \frac{\widehat{\kappa}(\Lambda(t))}{D} \Lambda'(t) = - \partial_t \, \widehat{\K}(\Lambda(t)),
\end{align*}
where
\begin{equation}  \label{eq:hatK_def}
\widehat \K(L) = \frac{1}{D} \int\limits_0^{L} d\ell\, \widehat{\kappa}(\ell).
\end{equation}
As a consequence, the limiting surviving fraction $M(t)$ and its
decrease rate $j(t)$ satisfy
\begin{subequations}  \label{eq:Mj_def}
\begin{align}  \label{eq:M_def}
M(t) & = \int\limits_\Omega dx\, c(x,t) = 1 - \widehat{\K}(\Lambda(t)),\\  \label{eq:jt_def}
j(t) & = - M'(t) = \frac{\widehat{\kappa}(\Lambda(t))}{D}\,  \Lambda'(t).
\end{align}
\end{subequations}
Since $\widehat{\kappa}(L) \geq 0$, the solution of the initial-value
problem (\ref{eq:v_problem}) is nonnegative, $c(x,t) \geq 0$, and thus
$M(t) \geq 0$, yielding
\begin{equation} \label{eq:KLambda1}
\widehat{\K}(\Lambda(t)) \leq 1  \qquad (t > 0). 
\end{equation}
At the same time, Eq. (\ref{eq:hatK_def}) implies that
$\widehat{\K}(L)$ is a nonnegative nondecreasing function of $L$.  A
priori, this function may exceed $1$ or even exhibit an unlimited
growth to infinity (as, e.g., in the case of a constant reactivity
when $\widehat{\K}(L) = qL$).  Despite a possible growth of
$\widehat{\K}(L)$, the inequality (\ref{eq:KLambda1}) remains
satisfied.  In fact, $\Lambda(t)$ is not an arbitrary function, it is
the solution of the coupled problem (\ref{eq:v_problem}).

The deterministic mean-field system (\ref{eq:v_problem}) is expected
to provide a leading-order description of the population dynamics at
large but finite $N$.  In particular, rescaling Eq.~(\ref{eq:uptake})
by $N$, one has $\E[\N_t]/N = \E\{\widehat{\K}(\Lambda_N(t))\}$.  For
bounded $\widehat{\kappa}(L)$, the assumed convergence of
$\Lambda_N(t)$ in mean to $\Lambda(t)$ should therefore give
$\E\{\widehat{\K}(\Lambda_N(t))\} \to \widehat \K(\Lambda(t)) = 1 -
M(t)$ as the leading-order mean reacted fraction.  In turn, the time
derivative of this quantity, $j(t) = -M'(t)$, can be interpreted as
the reaction flux per initial particle in the mean-field limit.  We
emphasize that pointwise convergence of the finite-$N$ flux per
particle, $J_N(t)/N$, to $j(t)$, requires a separate mathematical
argument.  As rigorous justification of these mathematical statements
is beyond the scope of this paper, we use the above description as the
formal mean-field approximation.

For a constant reactivity $\widehat{\kappa}(L) = qD$, the diffusion
problem in Eqs. (\ref{eq:v_diff}, \ref{eq:v_Robin}) decouples from
$\Lambda(t)$ and determines the survival probability rescaled by
$|\Omega|$: $c(x,t) = S_q(t|x)/|\Omega|$.  As a consequence, $M(t)$
from Eq. (\ref{eq:M_def}) is the survival probability averaged over
the uniform initial position, and $j(t)$ is equal to $|\Omega|^{-1}
\int\nolimits_\Omega dx \, J_q(t|x)$, thus being the volume-averaged flux.
After averaging over the independent uniform initial positions, we
have simply $J_N(t)/N = j(t)$ for any $N$, not only in the limit.
This is not surprising given that the reaction events are uncoupled.

\subsection{Integral equation}

For a given $\Lambda(t)$, the solution of the initial-value problem
(\ref{eq:v_problem}) can be represented using Green's formula as
\begin{equation}  \label{eq:v_G0_integral}
c(y,t) = \frac{1}{|\Omega|} - \int\limits_0^t dt' \, \widehat\kappa(\Lambda(t'))
\int\limits_\Gamma dx \, G_0(y,t-t'|x) \,c(x,t') ,
\end{equation}
where $G_0(y,t|x)$ is the Neumann heat kernel, with reflection on the
entire boundary, including $\Gamma$.  One gets thus a closed system of
two equations for $\Lambda(t)$ and for the restriction of $c(y,t)$ on
$\Gamma$:
\begin{subequations}  \label{eq:vLambda_system}
\begin{align} \label{eq:v_integral}
c(y,t) & = \frac{1}{|\Omega|} - \int\limits_0^t dt' \, \widehat\kappa(\Lambda(t'))
\int\limits_\Gamma dx \, G_0(y,t-t'|x) \,c(x,t') , \\
\Lambda(t) & = D \int\limits_0^t dt' \int\limits_{\Gamma} dx \, c(x,t').
\end{align}
\end{subequations}
The Neumann heat kernel represents reflected diffusion in $\Omega$,
$\Lambda(t)$ accounts for the collective exposure per particle,
whereas $\widehat{\kappa}(L)$ incorporates surface reaction mechanism
and induces coupling.

\subsection{Long-time behavior}

By introducing the average density on $\Gamma$,
\begin{equation}
C(t) = \frac{1}{|\Gamma|}\int\limits_\Gamma dy\,c(y,t),
\end{equation}
the mean-field flux and the exposure rate are given by
\begin{equation} \label{eq:jt_vt}
j(t) = \widehat{\kappa}(\Lambda(t))|\Gamma| C(t),  \qquad \Lambda'(t) = D|\Gamma| C(t).
\end{equation}
In the long-time limit, the Neumann heat kernel approaches
$1/|\Omega|$.  Setting
\begin{equation*}
h(t|x) = \frac{1}{|\Gamma|} \int\limits_\Gamma dy\, \left(G_0(y,t|x)-\frac{1}{|\Omega|}\right),
\end{equation*}
averaging Eq.~(\ref{eq:v_integral}) over $\Gamma$, and using $\int_0^t
dt'\,j(t')=1-M(t)$, we obtain
\begin{equation} \label{eq:vt2}
C(t) = \frac{M(t)}{|\Omega|} - \int\limits_0^t dt'\int\limits_\Gamma dx\, h(t-t'|x)\,\widehat{\kappa}(\Lambda(t'))c(x,t').
\end{equation}
The first term is the boundary density associated with a uniform
distribution of the surviving mass $M(t)$.  The second term accounts
for the spatial depletion caused by earlier reactions.  Setting 
\begin{equation}  \label{eq:Hdef}
H(t) = \sup\limits_{x\in\Gamma} \lvert h(t|x)\rvert ,
\end{equation}
one can check that, on a smooth boundary, $H(t) = O(t^{-1/2})$ at
short times and decays exponentially at long times.  Thus the
magnitude of the correction in Eq.~(\ref{eq:vt2}) is bounded by
$\int_0^t dt'\,H(t-t')j(t')$.  The correction can nevertheless be of
the same order as $M(t)$ when the limiting reactivity is positive.

To examine the long-time behavior, we distinguish incomplete and
complete uptake according to the value of $\widehat{\K}(\infty)$: if
$\widehat{\K}(\infty)<1$, a positive fraction of the particles
survives and $\Lambda(t)\to\infty$; in turn, if $\widehat{\K}(\infty)
\geq 1$, uptake is complete and $\Lambda(t)\to\Lambda_*$, where
\begin{equation*}
\Lambda_* = \inf\{L\geq0:\widehat{\K}(L) = 1\},  \qquad \inf\varnothing=\infty.
\end{equation*}
For complete uptake, we assume that the limit $\kappa_* = \lim_{L\uparrow
\Lambda_*} \widehat{\kappa}(L)$ exists and is finite.  We can now
distinguish three asymptotic regimes:

(i) {\it Incomplete uptake:} $\widehat{\K}(\infty) < 1$.

(ii) {\it Complete uptake with vanishing limiting reactivity:}
$\widehat{\K}(\infty) \geq 1$ and $\kappa_*=0$.  

(iii) {\it Complete uptake with positive limiting reactivity:}
$\widehat{\K}(\infty) \geq 1$ and $\kappa_*>0$.

\subsubsection{Incomplete uptake.}
If $\widehat K(\infty)<1$ and the reactivity $\widehat{\kappa}(L)$ is
bounded, the flux is bounded and integrable, so the second term in
Eq.~(\ref{eq:vt2}) tends to zero. Since $M(t)\ge
1-\widehat{\K}(\infty) > 0$, the mean boundary density stays bounded
away from zero at large times.  Thus $\Lambda(t) \to \infty$ and
\begin{equation}  \label{eq:bounded_asympt1}
M(t) \to M_\infty = 1-\widehat{\K}(\infty),\qquad  C(t)\to\frac{M_\infty}{|\Omega|},
\qquad \Lambda(t) \sim D\gamma M_\infty t,
\end{equation}
where $\gamma = |\Gamma|/|\Omega|$.  For instance, if
$\widehat{\kappa}(L)\sim c L^{-\alpha-1}$ with $c > 0$ and $\alpha >
0$, the reaction flux has the asymptotic form
\begin{equation} \label{eq:j_case1}
j(t)\sim c\gamma M_\infty(D\gamma M_\infty t)^{-\alpha-1}.
\end{equation}

\subsubsection{Complete uptake with vanishing limiting reactivity.}
When $\widehat{\K}(\infty) \geq 1$ and
$\widehat{\kappa}(\Lambda(t))\to 0$ as $t\to\infty$, all particles
eventually react, $M(t)\to 0$, and diffusion equilibrates the
surviving density faster than reactions reduce its mass.  To see this
in Eq.~(\ref{eq:vt2}), note that smoothing over a fixed time interval
gives $C(t) = O(M(t))$, so $j(t)/M(t) \to 0$.  Moreover, comparison
with a constant Robin problem of sufficiently small reactivity bounds
$M(t-t')/M(t)$ by a constant times $e^{\varepsilon t'}$ for
sufficiently late $t-t'$, with $\varepsilon$ smaller than the
exponential decay rate of $H(t')$ from Eq. (\ref{eq:Hdef}).  After
division by $M(t)$, the part of the integral with $t-t'$ sufficiently
large is bounded by an integrable envelope proportional to
$H(t')e^{\varepsilon t'}$, and its integrand tends to zero at each
fixed lag $t'$ because $j(t-t')/M(t-t')\to 0$.  The contribution from
any fixed initial time interval is exponentially small compared with
$M(t)$.  The leading-order relations are
\begin{equation}  \label{eq:v_asympt2}
\fl 
C(t) \sim \frac{M(t)}{|\Omega|}, \qquad
\Lambda'(t) \sim D\gamma[1-\widehat{\K}(\Lambda(t))],
\qquad  j(t) \sim \gamma\widehat{\kappa}(\Lambda(t)) [1-\widehat{\K}(\Lambda(t))].
\end{equation}
Thus the asymptotic growth of the exposure $\Lambda(t)$ follows from a
scalar quadrature:
\begin{equation}  \label{eq:t_asympt}
\int\limits_0^{\Lambda(t)} \frac{dL}{1 - \widehat{\K}(L)} \sim D\gamma t.
\end{equation}

We distinguish two subcases:

(a) {\it Finite $\Lambda_*$.}
A finite $\Lambda_*$ occurs whenever $\widehat{\K}(\infty) > 1$, and
also when $\widehat{\K}(L)$ reaches $1$ at a finite exposure and stays
there.  If $\widehat{\kappa}(L)\sim c(\Lambda_*-L)^\beta$ as $L\uparrow
\Lambda_*$, with $c>0$ and $\beta>0$, then
\begin{equation}
\underbrace{\widehat{\K}(\Lambda_*)}_{=1} - \widehat{\K}(L) = \frac{1}{D} \int\limits_L^{\Lambda_*} dL' \, \widehat{\kappa}(L')
\sim \frac{c\, (\Lambda_*-L)^{\beta+1}}{D(\beta+1)} \,. 
\end{equation}
Substituting it into the second relation of Eq. (\ref{eq:v_asympt2})
gives $\Lambda'(t) \sim \tfrac{\gamma c}{\beta+1} (\Lambda_* -
\Lambda(t))^{\beta+1}$, from which
\begin{equation}
\Lambda_*-\Lambda(t)\sim \left(\frac{\beta\gamma c}{\beta+1}\,t\right)^{-1/\beta},
\end{equation}
and the surviving fraction $M(t)$ and reaction flux $j(t)$ decay as
$t^{-1-1/\beta}$ and $t^{-2-1/\beta}$, respectively.

(b) {\it Infinite $\Lambda_*$.}
If $\widehat{\K}(L)<1$ for every finite $L$, but $\widehat{\K}(\infty)
= 1$, and $\widehat{\kappa}(L) \to 0$ as $L\to\infty$, then
$\Lambda(t)\to\infty$ while $M(t)\to 0$.  Evaluating the integral in
Eq.~(\ref{eq:t_asympt}) for power-law and exponential tails gives the
following two examples.

(1) For a power-law tail $\widehat{\kappa}(L)\sim c L^{-\beta-1}$
with $c>0$ and $\beta > 0$, one has
\begin{equation*}
\underbrace{\widehat{\K}(\infty)}_{=1} - \widehat{\K}(L) = \frac{1}{D}\int\limits_L^\infty dL' \, \widehat{\kappa}(L') 
\sim \frac{c}{D\beta L^\beta} \,,
\end{equation*}
from which Eq.~(\ref{eq:t_asympt}) gives
\begin{equation}
\Lambda(t)\sim\left(\frac{\gamma c(\beta+1)}{\beta}\,t\right)^{1/(\beta+1)},
\qquad M(t)\sim\frac{c}{D\beta}[\Lambda(t)]^{-\beta}.
\end{equation}
Thus the surviving fraction $M(t)$ decays as $t^{-\beta/(1+\beta)}$,
and the flux has the asymptotic form
\begin{equation} \label{eq:jt_example}
j(t)\sim \frac{\beta M(t)}{(\beta+1) t} ,
\end{equation}
so that $j(t)$ decays as a power law with exponent $-2+1/(\beta+1)$,
ranging between $-2$ and $-1$.

(2) For an exponential tail $\widehat{\kappa}(L)\sim c \, e^{-L/L_0}$
with $c>0$ and $L_0>0$, one instead obtains
\begin{equation}
e^{\Lambda(t)/L_0}\sim\gamma c t, \qquad     M(t) \sim \frac{L_0}{D\gamma t} \,,\qquad
j(t) \sim \frac{L_0}{D\gamma t^2} \,.
\end{equation}
Thus an exponential decay of the reactivity with exposure produces a
power-law decay in physical time.  The flux exponent $-2$ is the limit
of $-2+1/(\beta+1)$ as $\beta\to\infty$.

\subsubsection{Complete uptake with positive limiting reactivity.}
Let $\Lambda_*$ be finite and suppose that $\widehat{\kappa}(L) \to
\kappa_* > 0$ as $L\to\Lambda_*$.  Then $\Lambda(t)\to\Lambda_*$ and
$M(t)\to0$.  Comparing the late-time evolution with constant Robin
problems whose reactivities lie just above and below $\kappa_*$ yields
\begin{equation}
\lim\limits_{t\to\infty} -\frac{\ln M(t)}{t} = \lambda_1(\kappa_*),
\qquad  M(t) \sim \frac{\kappa_*}{D}\,[\Lambda_*-\Lambda(t)].
\end{equation}
Here $\lambda_1(\kappa_*)$ is the principal eigenvalue of $-D\Delta$
with reactivity $\kappa_*$ on $\Gamma$ and reflection on
$\pa\setminus\Gamma$.  The reaction flux has the same decay rate
$\lambda_1(\kappa_*)$ as the surviving fraction, $j(t) \propto
e^{-\lambda_1(\kappa_*)t}$, up to eventual power-law prefactor or
stretched-exponential subleading correction.

The exponential decay of $M(t)$ and $j(t)$ is a typical feature of
diffusion-reaction dynamics in a bounded domain.  In contrast, the
examples in the first two regimes show how a decreasing reactivity can
yield atypical, power-law decay.  Moreover, if the integrated
reactivity is sufficiently small, a positive fraction of the particles
survives indefinitely despite repeated returns to the reactive
surface.

\subsection{Power-law reactivity model}

In order to illustrate the above asymptotic relations, we consider a
power-law reactivity model
\begin{equation}  \label{eq:kappa_power}
\widehat{\kappa}(L) = \kappa_0 (1 + L/L_0)^{-\alpha- 1} ,
\end{equation}
for which
\begin{equation}
\widehat{\K}(L) = \left\{
\begin{array}{ll} \frac{\nu}{\alpha} (1 - (1 + L/L_0)^{-\alpha}) & \alpha \ne 0 ,\\
\nu \ln(1 + L/L_0) & \alpha = 0, \\ \end{array} \right.
\end{equation}
with $\nu = \kappa_0 L_0/D$.  If $\alpha > 0$, $\widehat{\K}(L)$ is
bounded by $\widehat{\K}(\infty) = \nu/\alpha$.  We can now recognize
three aforementioned regimes:

(i) $\alpha>\nu$ gives incomplete uptake and $j(t)\propto
t^{-\alpha-1}$;

(ii.b) $\alpha = \nu$ gives complete uptake at infinite exposure, with
vanishing limiting reactivity; setting $\beta = \nu$ to
Eq. (\ref{eq:jt_example}) gives a power-law decay of $j(t)$ with
exponent $-2 + 1/(\nu+1)$;

(iii) $0 < \alpha <\nu$ gives complete uptake at finite $\Lambda_* =
L_0 \bigl( (1 - \alpha/\nu)^{-1/\alpha} - 1\bigr)$, with positive
limiting reactivity $\widehat{\kappa}(\Lambda(t))\to
\widehat{\kappa}(\Lambda_*) = \kappa_* = \kappa_0
(1-\alpha/\nu)^{1+1/\alpha} > 0$.  We have thus an exponential decay
of $j(t)$, with the rate $\lambda_1(\kappa_*)$.  Note that the
exponential decay actually holds for any $\alpha \leq 0$ because
$\widehat{\K}(L)$ grows to infinity, ensuring the existence of a
finite $\Lambda_*$ and a finite $\kappa_* > 0$.

Remarkably, the classification of these long-time asymptotic regimes
is controlled via $\nu$ by the initial reactivity $\kappa_0$ and the
scale $L_0$.  In other words, the long-time behavior is extremely
sensitive to the initial setting.

\subsection{Limiting uptake for finite $N$}

It is instructive to compare the exact finite-$N$ terminal uptake with
the asymptotic large-$N$ prediction of the mean-field description from
Sec. \ref{sec:mean-field}.  For this purpose, we analyze the
distribution and the mean value of the terminal reaction count
$\N_\infty$ for finite $N$.  We consider both cases of unscaled and
rescaled reactivity.

For a single particle ($N = 1$), the uptake can be evaluated directly
from Eq. (\ref{eq:Nt_one}) by using the distribution of the boundary
local time \cite{Grebenkov19a}.  In particular, as the boundary local
time $\ell_1(t)$ in a bounded domain diverges as $t\to \infty$, the
asymptotic value of the uptake is $\E\{\N_\infty\} = 1 -
e^{-\K(\infty)}$.  This result can be generalized to $N$ particles.

\subsubsection*{Case $\K(\infty) < \infty$.}

Let us first consider the case of unscaled reactivity $\kappa(L)$.
According to Eq. (\ref{eq:uptake}), the expected number of reacted
particles has a uniform upper bound, $\E\{\N_t\} \leq \K(\infty) <
\infty$, for any $t$, including the limit $t\to\infty$.  As a
consequence, the fraction $\E\{\N_t\}/N$ of reacted particles vanishes
as $N\to\infty$.  If at least one particle survives indefinitely, its
boundary local time grows without bound.  If all $N$ particles react,
the exposure stops at the last reaction.  Thus, the terminal count is
\begin{equation}
\N_\infty = \min(N,\zeta), 
\end{equation}
where $\zeta$ is a Poisson random variable with mean $\K(\infty)$.
The mean limiting uptake can thus be found as
\begin{align}  \nonumber
\E\{\N_\infty\} & = \sum\limits_{n=1}^\infty \min(N,n) \, e^{-\K(\infty)} \frac{[\K(\infty)]^n}{n!} \\  \label{eq:meanNinf}
& = \K(\infty) - e^{-\K(\infty)}  \sum\limits_{n=N+1}^{\infty} (n-N) \, \frac{[\K(\infty)]^n}{n!} .
\end{align}
For any fixed $0 < \K(\infty) < \infty$, the correction is asymptotic
to the first nonzero term of the tail,
$e^{-\K(\infty)}[\K(\infty)]^{N+1}/(N+1)!$, and thus vanishes
extremely fast as $N$ increases, making the limiting uptake very close
to the integrated reactivity $\K(\infty)$.

This computation can be easily extended to the case of rescaled
reactivity, $\kappa_N(L) = \widehat{\kappa}(L/N)$, for which the
integrated reactivity is
\begin{equation*}
\K_N(L) = \frac{1}{D} \int\limits_0^L dL' \, \kappa_N(L') 
= \frac{1}{D} \int\limits_0^L dL' \, \widehat{\kappa}(L'/N) = N\, \widehat{\K}(L/N).
\end{equation*} 
In the limit $L\to\infty$, substitution of $\K_N(\infty) = N
\widehat{\K}(\infty)$ into Eq. (\ref{eq:meanNinf}) yields
\begin{equation}  \label{eq:meanNinf2}
\frac{\E\{\N_\infty\}}{N} = \widehat{\K}(\infty) - \frac{e^{-N\widehat{\K}(\infty)}}{N} \sum\limits_{n=N+1}^{\infty} (n-N) \, 
\frac{[N\widehat{\K}(\infty)]^n}{n!} .
\end{equation}
The emergence of $N$ from rescaling changes the asymptotic behavior.
Depending on the value of $\xi = \widehat{\K}(\infty)$, we can
distinguish three regimes as $N\to \infty$:

(i) If $0 < \xi < 1$, the sum in Eq. (\ref{eq:meanNinf2}) is an
exponentially small correction:
\begin{equation}
\widehat{\K}(\infty) - \frac{\E\{\N_\infty\}}{N} \sim \frac{\xi \, e^{-N(\xi - 1 - \ln(\xi))}}{(1-\xi)^2 \sqrt{2\pi N^3}}  \,.
\end{equation} 
This relation is consistent with the mean-field prediction
(\ref{eq:bounded_asympt1}), in which $1-M_\infty =
\widehat{\K}(\infty)$ is the fraction of reacted particles.  As $N$
increases, the difference between the mean-field prediction of the
terminal mean uptake and its exact finite-$N$ value vanishes
exponentially.  However, the rate of this exponential decay, $\xi - 1
- \ln(\xi) > 0$, gets smaller and smaller as $\xi$ approaches $1$.

(ii) If $1 < \xi < \infty$, the mean-field description predicts
complete uptake, and the finite-$N$ mean reacted fraction approaches
$1$.  It is therefore convenient to rewrite Eq. (\ref{eq:meanNinf2})
in an exact equivalent form
\begin{equation}  \label{eq:meanNinf3}
\frac{\E\{\N_\infty\}}{N} = 1 - e^{-N\widehat{\K}(\infty)}  \sum\limits_{n=0}^{N-1} (1-n/N) \, \frac{[N\widehat{\K}(\infty)]^n}{n!} \,.
\end{equation}
One can then show that the sum is again an exponentially small
correction:
\begin{equation}
1 - \frac{\E\{\N_\infty\}}{N} \sim \frac{\xi \, e^{-N(\xi - 1 - \ln(\xi))}}{(\xi-1)^2 \sqrt{2\pi N^3}}  \,.
\end{equation}
One sees that the fraction $\E\{\N_\infty\}/N$ is indeed close to $1$,
in agreement with the mean-field prediction, and the deviation of this
approximation is exponentially small for large $N$.

(iii) If $\xi = 1$, the sum admits an exact explicit form:
\begin{equation}  \label{eq:meanNinf4}
\frac{\E\{\N_\infty\}}{N} = 1 - e^{-N} \frac{N^N}{N!} \,.
\end{equation}
Here, the finite-$N$ mean reacted fraction still close to $1$, but its
deficit decays as $1/\sqrt{2\pi N}$ by Stirling's formula.  In this
regime, the mean-field approximation is less accurate.

\subsubsection*{Case $\K(\infty) = \infty$.}

The situation is different if $\K(\infty) = \infty$ because all $N$
particles eventually react.  Determining the flux at fixed time as
$N\to\infty$ then requires additional information about the behavior
of $\kappa(L)$ at large exposure.  To illustrate this point, we
consider a particular case of a bounded unscaled reactivity
$\kappa(L)$ that converges to $\kappa_\infty = qD$ as $L\to\infty$.
For uniformly distributed initial positions, the mean uptake per
particle at each fixed $t>0$ converges to that for constant reactivity
$qD$,
\begin{equation}  \label{eq:NtN_lim}
\lim\limits_{N\to\infty}\frac{\E\{\N_t\}}{N} = \frac{1}{|\Omega|}\int\limits_\Omega dx \, [1-S_{q}(t|x)].
\end{equation}
Let $j(t)$ be the time derivative of the limiting mean uptake per
initial particle in Eq.~(\ref{eq:NtN_lim}):
\begin{equation}
j(t) = \frac{d}{dt} \left[\frac{1}{|\Omega|} \int\limits_\Omega dx\, [1-S_q(t|x)]\right]
= \frac{1}{|\Omega|}\int\limits_\Omega dx\, J_q(t|x).
\end{equation}
Subtracting Eq.~(\ref{eq:NtN_lim}) at times $t_1$ and $t_2$ gives the
convergence of the mean uptake per initial particle over any fixed
interval $[t_1,t_2]$:
\begin{equation*}
\lim\limits_{N\to\infty}\frac{1}{N}\int\limits_{t_1}^{t_2} dt\, J_N(t) = \int\limits_{t_1}^{t_2} dt\, j(t).
\end{equation*}
In turn, pointwise convergence of $J_N(t)/N$ to $j(t)$ requires a
separate argument that is beyond the scope of this paper.

To understand Eq.~(\ref{eq:NtN_lim}), we fix a short time $t_0 > 0$
and set $\kappa_{\max}$ to be a finite upper bound on $\kappa(L)$.
Even in a reference system with constant reactivity $\kappa_{\max}$, a
positive fraction of the particles have already encountered the
surface and are still present at time $t_0$.  With the same diffusion
paths and reaction marks, these particles also survive in the original
system.  Their collective boundary local time is of order $N$ (which
is large), so the original system has already reached large exposure
by time $t_0$.  Its reactivity therefore remains close to
$\kappa_\infty = qD$ from $t_0$ onward.  The fraction removed before
$t_0$ is bounded by that in the reference system and tends to zero as
$t_0\to0$.  Thus, at any fixed positive time, the limiting mean uptake
is that for constant reactivity $qD$.

\subsection{Illustration for a ball}

To illustrate the predicted behavior, we consider diffusion-reaction
dynamics inside a ball of radius $R = 1$ with a fully reactive
boundary (i.e., $\Gamma = \pa$).  For such a symmetric domain, the
restriction of the solution $c(x,t)$ to $\pa$ does not depend on the
spatial coordinate: $c(x,t)|_{\Gamma} = C(t)$.  As a consequence, the
system (\ref{eq:vLambda_system}) is reduced to a scalar Volterra
equation
\begin{equation} \label{eq:vt_Volterra}
C(t) = \frac{1}{|\Omega|} - \int\limits_0^t dt' \, \widehat\kappa(\Lambda(t')) \, C(t') \, g_0(t-t'), 
\qquad \Lambda'(t)  = D|\Gamma| C(t),
\end{equation}
where
\begin{equation}
g_0(t) = \frac{1}{|\Gamma|} \int\limits_{\Gamma} dy \int\limits_{\Gamma} dx \, G_0(y,t|x)
= \gamma + \int\limits_{\Gamma} dx \, h(t|x),
\end{equation}
and the flux $j(t)$ is given by Eq. (\ref{eq:jt_vt}).

We solve the scalar Volterra system (\ref{eq:vt_Volterra}) by
approximating the reaction term on each time interval by a constant
and integrating the Neumann kernel over that interval.  We evaluate
the reactivity at the exposure at the beginning of the step and solve
implicitly for the boundary density at the end of the step.  The
spectral expansion of the Neumann kernel allows us to integrate each
exponential mode analytically over the time step and update its
contribution recursively, without summing over the entire time
history.  The resulting boundary density $C(t)$ is used to advance
$\Lambda(t)$ and compute the flux per initial particle: $j(t) = 4\pi
R^2\,\widehat{\kappa}(\Lambda(t))C(t)$.

\begin{figure}
\begin{center}
\includegraphics[width=0.49\columnwidth]{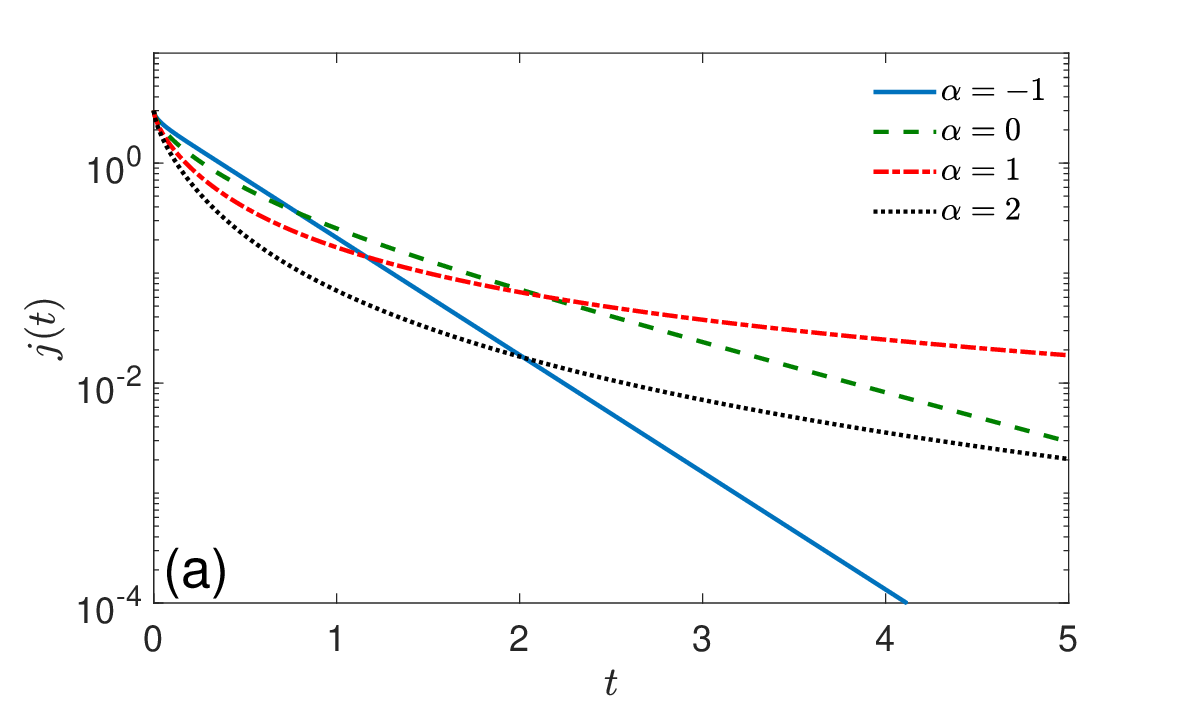} 
\includegraphics[width=0.49\columnwidth]{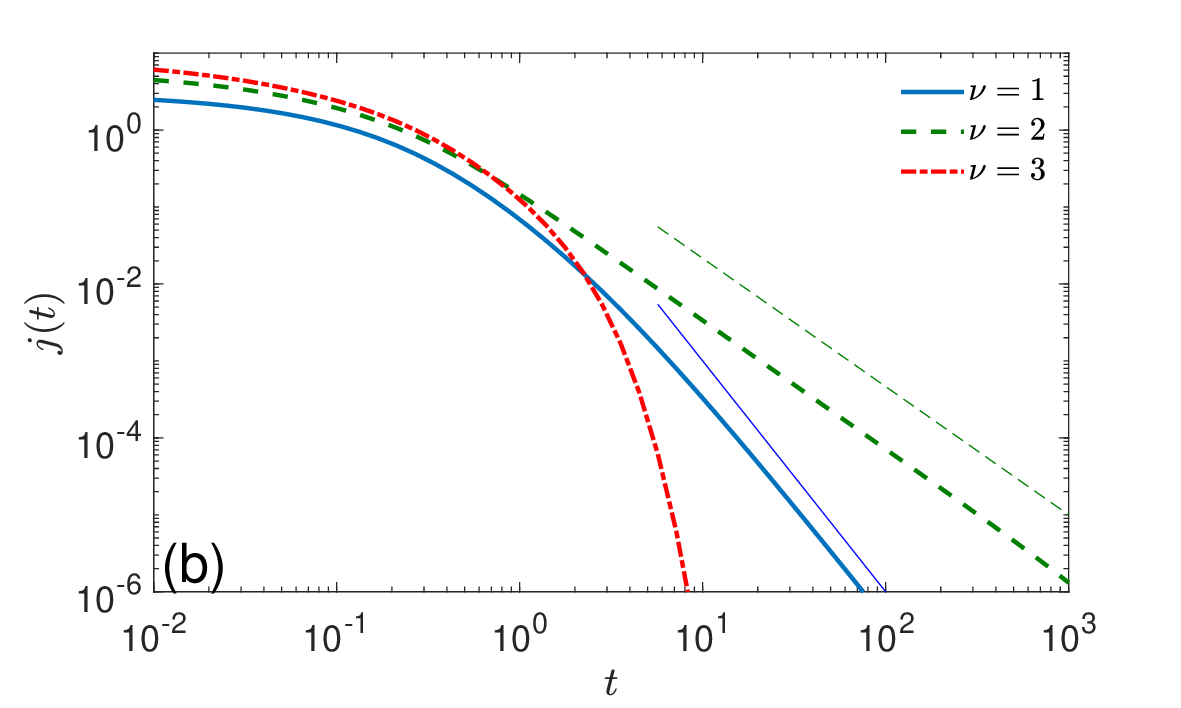} 
\end{center}
\caption{
Flux $j(t)$ computed for the unit ball ($R = 1$), with $D = 1$ and the
power-law model (\ref{eq:kappa_power}) with $L_0 = 1$.  Panel {\bf
(a)}: $\nu = 1$ (and thus $\kappa_0 = 1$) and four values of $\alpha$.
Panel {\bf (b)}: $\alpha = 2$ and three values of $\nu$.  The thin
lines in panel (b) indicate the predicted power-law decays with
exponents $-1-\alpha = -3$ and $-2+1/(\nu+1) = -5/3$ for $\nu = 1$ and
$\nu = 2$, respectively.  }
\label{fig:sphere_jt}
\end{figure}

Figure \ref{fig:sphere_jt} illustrates the behavior of the flux $j(t)$
and its long-time regimes.  In panel (a), we fix the initial
reactivity $\kappa_0 = 1$ (and thus $\nu = 1$), while the exponent
$\alpha$ is varied.  One can thus recognize the predicted exponential
($\alpha < \nu$) and power-law ($\alpha \geq \nu$) regimes.  In panel
(b), the exponent $\alpha = 2$ is fixed, whereas the initial
reactivity $\kappa_0$ (and thus $\nu$) is changed.  This illustrates
the sensitivity of the long-time behavior of $j(t)$ to the initial
reactivity, with the power-law regime for $\nu \leq 2$ and the
exponential regime for $\nu > 2$.

In order to assess the accuracy of the mean-field prediction for a
finite population, we perform Monte Carlo simulations with $N$
particles inside a ball of radius $R$.  We start by sampling $N$
independent uniform initial positions.  We use the standard
walk-on-spheres algorithm in the bulk, until a particle comes within a
distance $\epsilon/2$ of the boundary.  Once the particle is inside a
thin layer between two concentric spheres of radii $R-\epsilon$ and
$R$, we realize a single escape event from that layer \cite{Ye25}.
The exact solution of the escape problem for this domain allows us to
sample an increment of the boundary local time, whereas the excursion
duration is approximated by its conditional mean.  To synchronize the
particles, we let each positive increment grow linearly from the
conditional mean time of first wall contact to the shell exit.  The
sum of these increments advances the shared exposure $L_t$, as well as
the integrated reactivity by using the current value of $\kappa_N(L_t)
= \widehat{\kappa}(L_t/N)$, for a prescribed function
$\widehat{\kappa}(L)$.  We use the reaction thresholds of
Sec.~\ref{sec:model}, drawing a new unit-mean exponential increment
after each reaction.  When $K_N(L_t)$ reaches a reaction threshold, we
remove a particle whose interpolated boundary local time is increasing
at that instant.  If several particles are accumulating boundary local
time simultaneously, we choose one among them in proportion to how
much each contributes to the increase of $L_t$ over the same short
time interval.  If only one particle is contributing at the crossing,
that particle is removed.  This choice is needed because the linearly
interpolated boundary-local-time increments of several particles can
overlap.  The removed particle retains its contribution to $L_t$ up to
the reaction time and supplies no further boundary local time.  We
repeat the simulation $M$ times and record the cumulative reaction
count $\N_t$ and the collective exposure $L_t$ at the prescribed
observation times.  In the following illustration, we use $\epsilon =
10^{-2}$ and $M = 10^4$.

\begin{figure}
\begin{center}
\includegraphics[width=0.49\columnwidth]{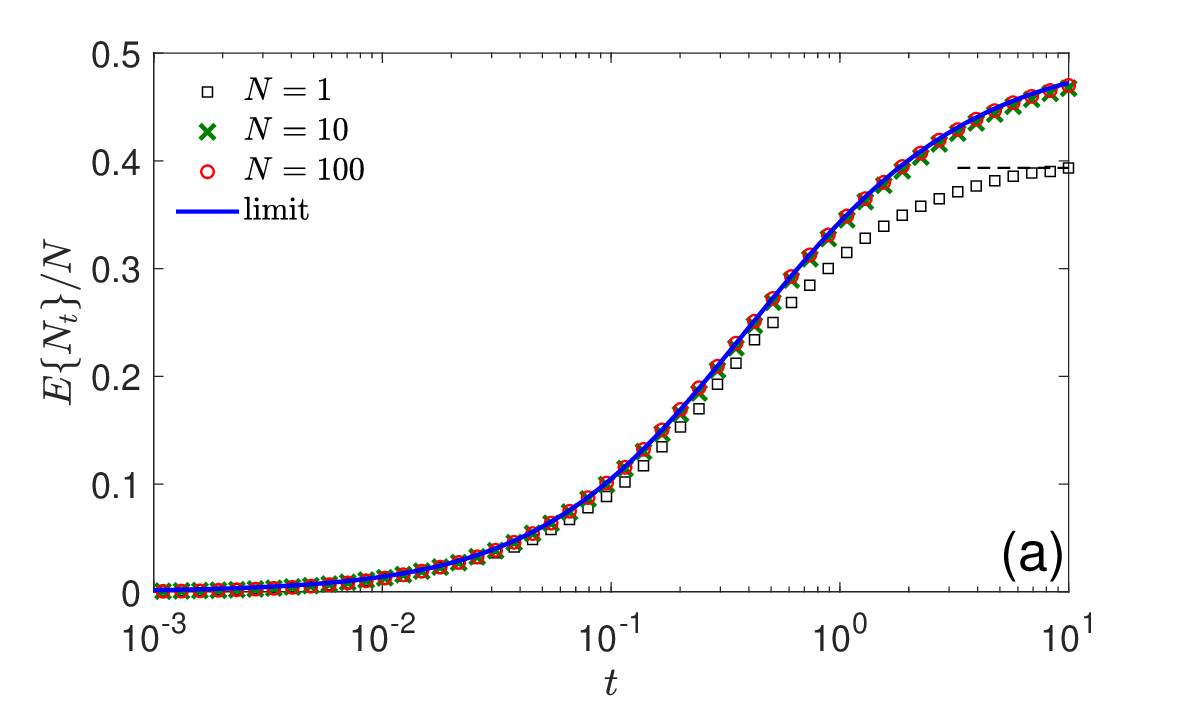} 
\includegraphics[width=0.49\columnwidth]{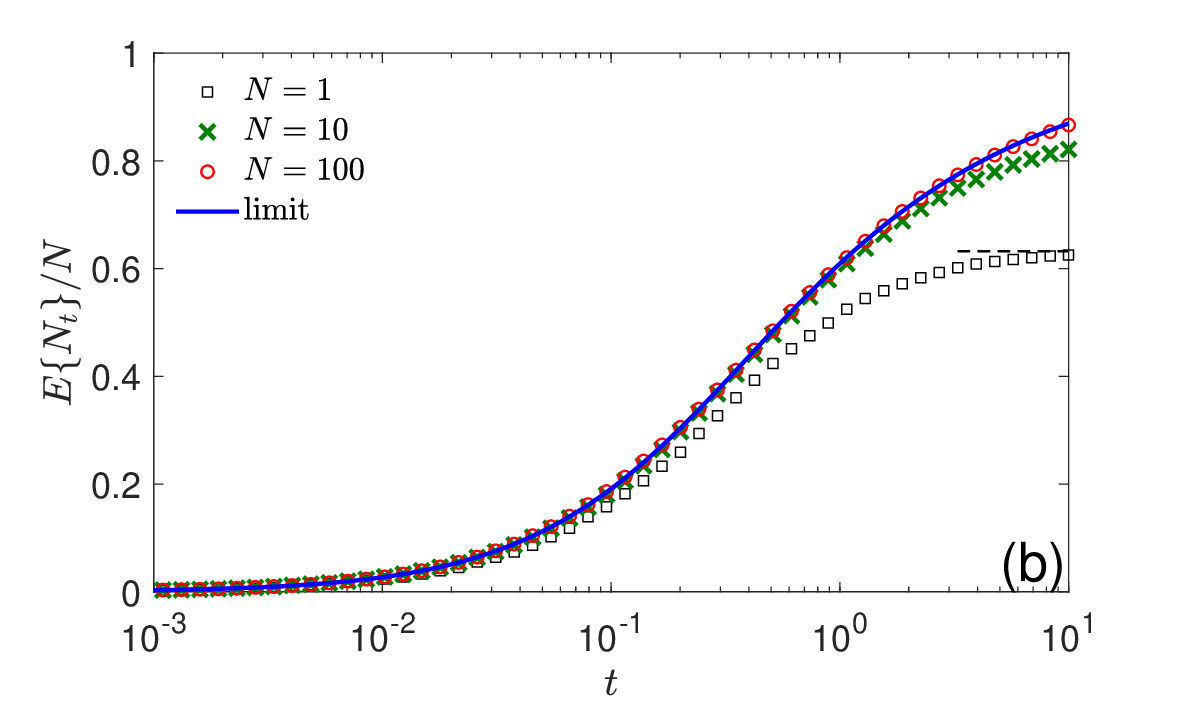} 
\end{center}
\caption{
Fraction of reacted particles, $\E\{\N_t\}/N$, computed for the unit
ball ($R = 1$), with $D = 1$ and the power-law model
(\ref{eq:kappa_power}) with $L_0 = 1$, $\alpha = 1$, and two values of
$\kappa_0$: $0.5$ {\bf (a)} and $1$ {\bf (b)}.  The solid line shows
the mean-field prediction $\widehat{\K}(\Lambda(t))$ from the
numerical solution of Eq. (\ref{eq:vt_Volterra}).  Symbols show the
results of Monte Carlo simulations with $N = 1$, $N = 10$, and $N =
100$ uniformly distributed particles, where the rescaled reactivity
$\kappa_N(L) = \widehat{\kappa}(L/N)$ was used.  Horizontal dashed
line indicates the theoretical fraction $1-e^{-\K(\infty)}$ for a
single particle: $1-e^{-0.5} \approx 0.3935$ and $1-e^{-1}
\approx 0.6321$, respectively.  }
\label{fig:sphere_Nt}
\end{figure}

Figure \ref{fig:sphere_Nt} presents the fraction of reacted particles
for the power-law model (\ref{eq:kappa_power}) with $L_0 = 1$,
$\alpha= 1$, and two initial reactivities: $\kappa_0 = 0.5$ and
$\kappa_0 = 1$.  In both cases, the integrated reactivity
$\widehat{\K}(L)$ approaches $\widehat{\K}(\infty) = \kappa_0 L_0/D$
as $L\to \infty$.  Our mean-field description gives this fraction as
$1 - M(t) = \widehat{\K}(\Lambda(t))$, shown by solid line.  For
comparison, symbols show the estimation of $\E\{\N_t\}/N$ from Monte
Carlo simulations.  One observes an excellent agreement for $N = 100$;
even for $N = 10$, the agreement is good, except for minor deviations
at long times.  In panel (b), $\widehat{\K}(\infty) = 1$, and
Eq. (\ref{eq:meanNinf4}) gives finite-$N$ terminal mean reacted
fractions of $0.8749$ for $N = 10$ and $0.9601$ for $N = 100$,
compared with a mean-field limit of $1$.  In the extreme case of a
single particle ($N = 1$), the mean-field approximation expectedly is
not accurate.

\section{Thermodynamic limit in exterior domains}
\label{sec:exterior}

In this section, we examine the large-$N$ limit for exterior domains.
Let $\Omega = \R^d \setminus {\mathcal O}$ be the exterior of a
compact obstacle ${\mathcal O}$, with a reactive patch $\Gamma \subset
\pa$.  We sample the initial positions of $N$ particles independently
and uniformly in a region $\Omega_V\subset\Omega$ of volume $V$.  The
region $\Omega_V$ specifies only the initial positions so that after
initialization, the particles diffuse throughout $\Omega$.  We take
the thermodynamic limit by letting $\Omega_V$ exhaust $\Omega$ and
sending $N$ and $V$ to infinity by keeping the density $\rho = N/V >
0$ fixed.  In this limit, the initial positions form a Poisson point
process of intensity $\rho$: the numbers of particles initially
present in disjoint subregions are independent, and the mean number in
a subregion $A$ is $\rho|A|$.  As in Sec. \ref{sec:general}, we are
interested in the number $\N_t$ of particles that have reacted by time
$t$, its mean $\E\{\N_t\}$, and the reaction flux $J_N(t) =
\tfrac{d}{dt} \E\{\N_t\}$.

\subsection{Constant reactivity}

It is instructive to start by recalling the flux in the well-studied
case of a constant reactivity $\kappa(L) = qD$.  This setting
highlights some specific features of exterior domains and serves as a
benchmark for understanding the effect of exposure-dependent
reactivity.

In this case, all particles diffuse and react independently, and the
statistics of $\N_t$ is fully explicit.  A single particle initially
sampled uniformly in $\Omega_V$ reacts on $\Gamma$ by time $t$ with
probability
\begin{equation}
p_V(t) = \frac{1}{V}\int\limits_{\Omega_V} dx \, (1 - S_q(t|x)) .
\end{equation}
The random number of distinct particles that reacted on $\Gamma$ by
time $t$, $n_{t,N}$, therefore has a binomial distribution with
parameters $N$ and $p_V(t)$:
\begin{equation}
\P(n_{t,N} = k) = \binom Nk [p_V(t)]^k (1-p_V(t))^{N-k} \qquad (k=0,\ldots,N).
\end{equation}
At fixed $t$, the reaction probability $1-S_q(t|x)$ decays rapidly
with the distance from the compact obstacle and is integrable over
$\Omega$.  Hence $p_V(t)\to 0$ in the thermodynamic limit, whereas
\begin{equation}  \label{eq:Poisson_Lambda}
Np_V(t)\longrightarrow \eta(t) = \rho \int\limits_\Omega dx \, (1 - S_q(t|x)) .
\end{equation}
The number of reactions by time $t$, $n_{t,N}$, thus converges to a
random variable $\N_t$, which has the Poisson distribution with mean
$\eta(t)$:
\begin{equation}
\P(\N_t = k) = e^{-\eta(t)} \frac{[\eta(t)]^k}{k!}  \qquad (k = 0,1,2,\ldots). 
\end{equation}
In particular, the reaction flux is proportional to the integral of
the single-particle flux $J_q(t|x)$ over the starting point:
\begin{equation}  \label{eq:Jt_constant_react_ext}
J(t) = \rho \int\limits_{\Omega} dx \, J_q(t|x) .
\end{equation}
Here, the notation $J(t)$ without subscript refers to the
thermodynamic limit.  Integrating the diffusion equation $\partial_t
S_q(t|x) = D \Delta S_q(t|x)$ over $x\in\Omega$ yields an alternative
representation:
\begin{equation}  \label{eq:Jt_Sq_constant}
J(t) = \rho qD \int\limits_{\Gamma} dx \, S_q(t|x) .
\end{equation}

In the limit $q\to \infty$, one deals with a perfectly reactive patch
$\Gamma$ and thus focuses on the first-passage statistics.  One sees
that the key difference with the case of bounded domains is that only
finitely many distinct particles reach $\Gamma$ by any fixed time,
even in the infinite bath.  This observation implies that in the
general case of exposure-dependent reactivity $\kappa(L)$, there is no
need for rescaling the reactivity $\kappa(L)$ via
$\widehat{\kappa}(L/N)$ as in Sec. \ref{sec:bounded}.  In fact, at any
fixed observation time $t$, the collective exposure $L_t$ remains
finite in the thermodynamic limit $N,V\to\infty$ at fixed density
$\rho = N/V$.  Hence $L_t/N$ tends to zero, and the rescaled
reactivity $\widehat{\kappa}(L_t/N)$ tends to $\widehat{\kappa}(0)$ if
$\widehat{\kappa}$ is right-continuous at zero.  For this reason, we
do not perform this rescaling for exterior domains.

\subsection{Limiting distribution}
\label{sec:exterior_Ninf}

Before discussing the transient behavior of the flux $J(t)$, we
analyze the distribution of the terminal reaction count $\N_\infty$.

First, we consider the same Poisson bath with the entire boundary,
including $\Gamma$, made reflecting (i.e., without any reaction).  Let
$L_t^{(0)}$ denote the sum of the boundary local times accumulated on
$\Gamma$ by all particles up to time $t$.  Independence of the Poisson
trajectories gives
\begin{align}   \label{eq:Phi0}
\Phi_0(q,t) & = \E\{ e^{-qL_t^{(0)}}\}
= \lim\limits_{N,V\to \infty} \prod\limits_{i=1}^N \frac{1}{V} \int\limits_{\Omega_V} dx_i \, S_q(t|x_i)  \\ \nonumber
& = \lim\limits_{N,V\to \infty} \left(1- \frac{1}{V} \int\limits_{\Omega_V} dx \, (1-S_q(t|x))\right)^N   
 = \exp\left[-\rho\int\limits_\Omega dx \, \bigl(1-S_q(t|x)\bigr)\right].
\end{align}
The moment-generating function $\Phi_0(q,t)$ fully determines the
distribution of $L_t^{(0)}$.

For any space dimension $d \geq 2$, the exposure $L_t^{(0)}$ in the
reflecting reference bath grows without bound almost surely.  To see
this, choose a sphere of radius $R$ enclosing the obstacle.  A
particle starting at distance $r > R$ from its center reaches this
sphere with probability $(R/r)^{d-2}$ for $d\geq3$, and with
probability $1$ for $d=2$ by planar recurrence.  From any point on the
enclosing sphere, the probability of accumulating at least some fixed
boundary local time $\ell_0>0$ on $\Gamma$ is bounded below by a
positive constant.  For both $d = 2$ and $d \geq 3$, the expected
number of particles starting in a distant shell of thickness $dr$ and
eventually supplying at least $\ell_0$ is therefore bounded below by a
positive constant times $\rho r\,dr$.  The integral over all distant
shells diverges.  In the reflecting reference bath, each particle
independently contributes at least $\ell_0$ with a probability
determined by its starting position.  The number of such particles
starting within distance $r$ of the center is therefore Poisson
distributed, with a mean that diverges as $r\to\infty$.  Hence
infinitely many particles contribute at least $\ell_0$ almost surely.

The actual exposure $L_t$ also grows without bound.  In fact, if it
remained bounded, its integrated reactivity $\K(L_t)$ would remain
bounded and only finitely many reaction thresholds could be crossed.
Only finitely many trajectories would then be stopped by reactions,
whereas infinitely many of the trajectories supplying at least
$\ell_0$ in the reference system would therefore still contribute to
$L_t$, contradicting boundedness.

Consequently, $\K(L_t)$ approaches $\K(\infty)$, and every reaction
threshold strictly below $\K(\infty)$ is crossed at a finite physical
time.  As discussed in Sec. \ref{sec:model}, the reaction thresholds
form a unit-rate Poisson process along the integrated reactivity axis
$u = \K(L)$.  The $n$-th reaction occurs at the physical time when
$\K(L_t)$ first reaches the $n$-th threshold.  Hence, if $\K(\infty) <
\infty$, the total number of reactions, $\N_\infty$, is the Poisson
random variable with the mean $\K(\infty)$:
\begin{equation}
\P(\N_\infty = n) = e^{-\K(\infty)} \frac{[\K(\infty)]^n}{n!} \quad (n = 0,1,2,\ldots).
\end{equation}
Thus the mean terminal uptake is $\E\{\N_\infty\} = \K(\infty)$,
independently of the geometry and the bath density $\rho$, which
determine in turn how fast the exposure accumulates and hence when the
reactions occur.  In contrast, if $\K(\infty) = \infty$, infinitely
many reactions occur almost surely: $\P(\N_\infty = \infty) = 1$.

\subsection{Transient dynamics}

The above argument determined the limiting distribution of the number
$\N_t$ of reacted particles as $t\to\infty$.  In turn, the transient
dynamics remains yet unknown.  In sharp contrast to the case of
bounded domains in Sec. \ref{sec:bounded}, fluctuations in $\N_t$
persist, which makes finding a mean-field description challenging.
Let us provide one element of such a theoretical description.

Let $c(x,t)$ be the mean density of survivors and $j(x,t)$ the mean
reaction flux density on $\Gamma$, so that $J(t) = \int_\Gamma dx\,
j(x,t)$.  For the initially uniform Poisson bath (i.e., $c(x,0) =
\rho$), one has the depletion identity
\begin{equation}  \label{eq:c_j}
c(y,t) = \rho - \int\limits_0^t dt' \int\limits_\Gamma dx \, G_0(y,t-t'| x)\,j(x,t') ,
\end{equation}
which is analogous to Eq. (\ref{eq:v_G0_integral}) and holds for any
$\kappa(L)$.  Each particle removed at $x$ at time $t'$ would have
contributed $G_0(y,t-t'|x)$ to the reflecting bath.  Averaging these
missing contributions gives the convolution.  Even though $j(x,t) =
-D\partial_n c(x,t)|_\Gamma$, this relation does not close the system.
In fact, Eq. (\ref{eq:c_j}) is just a Green's function representation
of a general solution of the diffusion equation.  In other words,
Eq. (\ref{eq:c_j}) tells us how concentration results from a given
removal flux $j(x,t)$.

To determine the flux, we need a second relation that connects the
local reaction flux to the density of surviving particles at the
surface.  For constant reactivity $qD$, this relation is the Robin
condition $j(x,t) = qD\,c(x,t)$ on $\Gamma$.  In turn, for
exposure-dependent reactivity $\kappa(L)$, the reaction flux is
obtained by weighting the surviving boundary density in each
realization by its reactivity $\kappa(L_t)$ and then averaging.  This
weighted average depends on how the boundary density and the exposure
vary together.  The depletion identity gives the mean density for a
given flux, whereas another relation determining the flux is still
missing.

\subsection{One-switch reactivity}

The closure is possible in the particular case when the reactivity
$\kappa(L)$ switches between two values $q D$ and $\bq D$ at some
exposure $L_* > 0$:
\begin{equation}
\kappa(L) = \left\{
\begin{array}{ll}   q D  & (L < L_*) , \\  \bq D & (L \geq L_*) . \\ \end{array} \right.
\end{equation}
Let $c_q(y,t; L_*)$ be the contribution to the mean boundary density
$c(y,t)$ from realizations with $L_t<L_*$.  Since the exposure $L_t$
is nondecreasing, those realizations have evolved at constant
reactivity $qD$ throughout $[0,t]$.  The local flux then satisfies
\begin{equation}
j(y,t) = q D\,c_q(y,t;L_*) + \bq D \bigl(c(y,t) -  c_q(y,t;L_*)\bigr).
\end{equation}
The first term is the flux from realizations in which the surface
reactivity has yet to switch, which is thus proportional to $qD$.
Since $c_q(y,t;L_*)$ is the contribution of these realizations to the
mean boundary density $c(y,t)$, the difference $c(y,t)-c_q(y,t;L_*)$
is the contribution from realizations with $L_t\geq L_*$.  The current
reactivity in those realizations is $\bar qD$, which gives the second
term.  This is the second relation allowing to close the system.

Substituting this relation into the depletion identity (\ref{eq:c_j})
gives a closed linear Volterra equation on $\Gamma$:
\begin{align}  \label{eq:j_equation}
& j(y,t) + \bq D \int\limits_0^t dt' \int\limits_\Gamma dx \, G_0(y,t-t'| x)\,j(x,t')   
 = \bq D \rho + (q - \bq) D\,c_q(y,t; L_*). 
\end{align}
The geometry is encoded via the Neumann heat kernel $G_0$, whereas the
surface reaction kinetics is described by three parameters $q$, $\bq$
and $L_*$.  This integral equation can be solved exactly using the
heat kernel $G_{\bar q}(y,t|x)$.  Let $f(y,t) = \bq D \rho +
(q-\bq)D\,c_q(y,t;L_*)$ denote its right-hand side.  The depletion
$w(y,t) = \rho-c(y,t)$ has zero initial condition and satisfies the
diffusion equation with the forced Robin condition $D\partial_n w +
\bq D w = f$ on $\Gamma$.  Green's formula gives $w$ as the boundary
convolution of $G_{\bq}$ with $f$.  Substituting this representation
into $j = D\partial_n w = f - \bq D w$ yields
\begin{equation}
j(y,t) = f(y,t) - \bq D \int\limits_0^t dt' \int\limits_\Gamma dx\, G_{\bq}(y,t-t'|x)\,f(x,t'),\qquad y\in\Gamma.
\end{equation}
Integrating over $y\in\Gamma$ gives the reaction flux:
\begin{align}  \label{eq:Jswitch}
J(t) = {}& \rho \bq D \int\limits_\Gamma dy\, S_{\bq}(t|y)\\  \nonumber
& + (q-\bar q)D \int\limits_\Gamma dy\, \biggl[c_q(y,t;L_*) - \bq D \int\limits_0^t dt'
\int\limits_\Gamma dx\, G_{\bq}(y,t-t'|x) \, c_q(x,t';L_*)\biggr].
\end{align}
According to Eq. (\ref{eq:Jt_Sq_constant}), the first term is the
reaction flux for constant reactivity $\bq D$; in turn, the second
term proportional to $c_q$ accounts for the switch.  This exact
solution is one of the main results of this section.  The only missing
element is the exposure-restricted density $c_q(y,t; L_*)$.

\subsection{Exposure-restricted density}

For an infinite bath in contact with the reactive patch $\Gamma$ of
constant reactivity $qD$, let $L_t^{(q)}$ be the collective exposure,
including each particle's boundary local time accumulated before its
removal.  The distribution of $L_t^{(q)}$ is characterized by
$\Phi_q(q',t) = \E\{ e^{-q' L_t^{(q)}}\}$.  

To compute $c_q(y,t;L_*)$, let us sum the contributions of surviving
particles that are at $y$ at time $t$.  A particle that started at $x$
and acquired the boundary local time $\ell$ by time $t$ contributes
the density $e^{-q\ell}P(y,\ell,t|x)$.  By the Poisson property, the
remaining particles form an independent bath of the original intensity
$\rho$.  Their total exposure up to time $t$, denoted by $L_{\rm
rest}$, is independent of $\ell$ and has the same law as $L_t^{(q)}$.
We thus obtain
\begin{equation*}
c_q(y,t;L_*) = \rho \int\limits_\Omega dx \int\limits_0^\infty d\ell\,
e^{-q\ell}P(y,\ell,t|x)\, \E_{\rm rest}\!\left[ 1_{\{\ell+L_{\rm rest}<L_*\}} \right].
\end{equation*}
The indicator restricts the entire realization according to its total
exposure $\ell+L_{\rm rest}$.  To relax this coupling, it is
convenient to perform the Laplace transform with respect to the
threshold $L_*$:
\begin{equation*}
\fl
u_q(y,t;q') = \int\limits_0^\infty dL_* \, e^{-q'L_*} \, c_q(y,t;L_*) 
 = \rho \int\limits_\Omega dx \int\limits_0^\infty d\ell\,
e^{-q\ell}P(y,\ell,t|x)\, \E_{\rm rest}\!\left[ \frac{e^{-q'(\ell + L_{\rm rest})}}{q'} \right].
\end{equation*}
Since $L_{\rm rest}$ has the same law as $L_t^{(q)}$, one further gets
\begin{equation} 
u_q(y,t;q') = \rho \int\limits_\Omega dx \int\limits_0^\infty d\ell\,
e^{-q\ell}P(y,\ell,t|x)\, \frac{e^{-q'\ell}}{q'} \, \Phi_q(q';t).
\end{equation}
The integral over $\ell$ is the heat kernel $G_{q+q'}(y,t|x)$.  By
symmetry, its integral over the starting point $x$ equals the integral
of $G_{q+q'}(x,t|y)$ over the final position $x$, which is the
survival probability for a particle started at $y$.  We thus obtain
\begin{equation}
u_q(y,t;q') = \frac{\rho}{q'}\,\Phi_q(q',t)\,S_{q+q'}(t|y).
\end{equation}
The inverse Laplace transform of $u_q(y,t;q')$ with respect to $q'$,
evaluated at the prescribed threshold $L_*$ gives 
\begin{equation}  \label{eq:cq_inverse}
c_q(y,t;L_*) = \L^{-1}_{q'\to L_*} \left\{ \frac{\rho}{q'} \Phi_q(q';t)\, S_{q+q'}(t|y) \right\} .
\end{equation}

We note that the solution $c_q$ satisfies the following identity:
\begin{equation}  \label{eq:area}
D\int\limits_0^\infty dt  \int\limits_\Gamma dy \, c_q(y,t;L_*) = L_* ,
\end{equation}
which can be used as an independent check for numerics.  To show this
identity, one can count the exposure supplied before the threshold is
reached:
\begin{equation*}
dt \, D\int\limits_\Gamma dy \, c_q(y,t;L_*) = \E\!\left[1_{\{L_t^{(q)}<L_*\}}\, dL_t^{(q)} \right].
\end{equation*}
The right-hand side counts an exposure increment only while the whole
realization is below $L_*$.  Since $L_t^{(q)}$ starts at zero, is
continuous and nondecreasing, and eventually reaches every finite
level in the infinite bath, each realization supplies exactly $L_*$ of
exposure before reaching the threshold: $\int\nolimits_0^\infty
1_{\{L_t^{(q)}<L_*\}}\, dL_t^{(q)} = L_*$.  Taking the expectation
gives the identity (\ref{eq:area}).
Another useful relation is obtained by removing the exposure
restriction, i.e., by sending $L_*$ to infinity:
\begin{equation*}
\lim\limits_{L_*\to \infty} c_q(y,t; L_*) = \rho S_q(t|y). 
\end{equation*}

\subsection{Laplace transform of the reference exposure}

The final step is to compute $\Phi_q(q';t)$.  For this purpose, we
assign each particle an independent auxiliary exponential threshold
$\hat{\ell}'$ of rate $q'$ in its own boundary local time, and record
a mark if the particle crosses this threshold before reacting.
Conditional on the reference bath, the probability of no mark by time
$t$ is $\exp(-q'L_t^{(q)})$.  Thus $\Phi_q(q';t)$ is the probability
of no mark by time $t$.  For $q=0$, the reaction threshold
$\hat{\ell}$ is taken to be infinite.

As the reaction threshold $\hat{\ell}$ and the auxiliary threshold
$\hat{\ell}'$ are drawn independently, the first threshold that the
particle can reach in its boundary local time is $\zeta =
\min(\hat{\ell},\hat{\ell}')$.  For $\zeta$ to exceed $\ell$, both
thresholds must exceed $\ell$, so
\begin{equation*}
\P(\zeta > \ell) = \P(\hat{\ell} > \ell) \, \P(\hat{\ell}' > \ell) = e^{-(q+q')\ell},
\end{equation*}
i.e., $\zeta$ is exponential with rate $q+q'$.  Moreover, the
auxiliary threshold $\hat{\ell}'$ is the smaller one with probability
$q'/(q+q')$, independently of the minimum.  The probability that this
particle records a mark by $t$ is therefore
$\tfrac{q'}{q+q'}[1-S_{q+q'}(t|x)]$.  Since the initial positions are
Poisson-distributed and the particles are marked independently, the
number of marks by $t$ is a Poisson random variable.  Its zero-count
probability gives
\begin{equation}
\fl  \qquad
\Phi_q(q';t) =\exp\!\left(-\rho\,\frac{q'}{q+q'}\int\limits_\Omega dx [1-S_{q+q'}(t|x)]\right)
= \bigl[\Phi_0(q+q';t)\bigr]^{q'/(q+q')} .
\end{equation}
The spatial integral multiplied by $\rho$ gives the mean number of
reactions by time $t$ in a bath with constant reactivity $(q+q')D$.
Multiplying this count by $q'/(q+q')$ gives the mean number of
auxiliary marks recorded by time $t$.  Integrating the diffusion
equation $\partial_t (1 - S_{q+q'}(t|x)) = D\Delta (1-S_{q+q'}(t|x))$
over $x\in\Omega$ gives an alternative form
\begin{equation}  \label{eq:Phi_qq}
\Phi_q(q';t) = \exp\!\left[- \rho q' D \int\limits_0^t dt' \int\limits_{\Gamma} dx \, S_{q+q'}(t'|x)\right].
\end{equation}

The factor $\Phi_q(q';t)$ in Eq. (\ref{eq:cq_inverse}) induces a
nonlinear dependence of the exposure-restricted density $c_q(y,t;L_*)$
on the particle density $\rho$.  As a consequence, the solution
$j(x,t)$ of Eq. (\ref{eq:j_equation}) and thus the reaction flux
$J(t)$ inherit nonlinear dependence on $\rho$, in sharp contrast to
the case of constant reactivity, see
Eq. (\ref{eq:Jt_constant_react_ext}).  This is a direct consequence of
coupling due to surface reactivity.
In the dilute limit $\rho \to 0$, $\Phi_q(q';t)$ approaches $1$, so
that
\begin{align} \nonumber
c_q(y,t;L_*) & = \rho \L^{-1}_{q'\to L_*}  \left\{\frac{S_{q+q'}(t|y)}{q'}\right\} + O(\rho^2)
= \rho \, \E_y\{ e^{-q\ell_1(t)} \, 1_{\ell_1(t) < L_*} \} + O(\rho^2) \\
& = \rho \int\limits_0^{L_*} d\ell \, e^{-q\ell} \int\limits_{\Omega} dx \, P(x,\ell,t|y) + O(\rho^2).
\end{align}
In this limit, the exposure-restricted density is linear in $\rho$ and
proportional to the probability that a single particle survives to
time $t$ with boundary local time below $L_*$.

\subsection{Example of a spherical obstacle}

To illustrate the above analysis, we consider a spherical obstacle of
radius $R$ with $\Gamma = \pa$ in a three-dimensional bath of particle
density $\rho$.  Rotational invariance makes $c_q(y,t;L_*)$ uniform
over the spherical boundary.  Substituting $c_q(y,t; L_*) =
c_q(R,t;L_*)$ into Eq. (\ref{eq:Jswitch}) yields
\begin{equation}  \label{eq:switch}
J(t) = \rho \bq D |\Gamma| \, S_{\bq}(t|R)
 + (q-\bar q)D |\Gamma| \biggl[ c_q(R,t; L_*) - \bq D [g_{\bq} * c_q](t)\biggr],
\end{equation}
where $*$ denotes convolution in time, $c_q(R,t;L_*)$ and
$S_{\bq}(t|R)$ denote restrictions of $c_q(y,t; L_*)$ and
$S_{\bq}(t|y)$ on $\Gamma$, and
\begin{equation}
g_{\bq}(t) = \frac{1}{|\Gamma|} \int\limits_{\Gamma} dy \int\limits_{\Gamma} dx \, G_{\bq}(y,t| x).
\end{equation} 
For the exterior of a ball, the Robin heat kernel is known explicitly,
yielding the surface-averaged kernel and the survival probability
restricted on $\Gamma$:
\begin{align}  \label{eq:gq_sphere}
g_{\bq}(t) & = \frac{1}{\sqrt{\pi Dt}} - h_{\bq}\erfcx(h_{\bq}\sqrt{Dt}),    \qquad  h_{\bq} = \bq + 1/R, \\  \label{eq:Sq_extball}
S_{\bq}(t|R) & = \frac{1 + \bq R \erfcx(h_{\bq} \sqrt{Dt})}{1 + \bq R} \,, 
\end{align}
where $\erfcx(z) = e^{z^2}\erfc(z)$ is the scaled complementary error
function.  In turn, $c_q(R,t; L_*)$ is given by
Eq. (\ref{eq:cq_inverse}):
\begin{equation}  \label{eq:V_inverse}
c_q(R,t; L_*) = \L^{-1}_{q'\to L_*} \left\{ \frac{\rho}{q'} \Phi_q(q';t) \, S_{q+q'}(t|R) \right\} ,
\end{equation}
where $\Phi_q(q',t)$ is determined explicitly via
Eq. (\ref{eq:Phi_qq}), by using
\begin{equation}  \label{eq:primitive}
\fl
\int\limits_0^t dt' \, S_q(t'|R) = \frac{t}{1+qR} \bigg[1 + \frac{qR}{w^2}\left(\erfcx(w)-1+\frac{2w}{\sqrt{\pi}}\right) \bigg],
\quad w = \sqrt{Dt}(q + 1/R).
\end{equation}
We can therefore compute $c_q(R,t; L_*)$ by evaluating numerically the
inverse Laplace transform in Eq. (\ref{eq:V_inverse}).

Let us compare three scenarios of practical interest:

(i) Setting $\bq = q$, one retrieves the Collins--Kimball flux onto a
spherical surface of constant reactivity $qD$ \cite{Collins49}
\begin{equation*}
J_{\rm const}(t) = qD |\Gamma| \, \rho S_q(t|R).
\end{equation*}

(ii) Setting $\bq = 0$, one can model passivation of the reactive
patch by its interactions with diffusing particles.  In this case,
Eq. (\ref{eq:switch}) is reduced to
\begin{equation}
J_{\rm pass}(t) = q D |\Gamma| \,c_q(R,t; L_*).  
\end{equation}
Its time integral gives the mean number of reactions: $\E\{\N_\infty\}
= qL_*$ (see also Sec. \ref{sec:exterior_Ninf}).

(iii) Setting $q = 0$, one can model activation of the reactive patch
due to encounters with diffusing particles.  Writing $v(t) = \rho -
c_0(R,t; L_*)$ gives
\begin{equation}
J_{\rm act}(t) = \bq D |\Gamma| \bigl[v(t) - \bq D (g_{\bq} * v)(t)\bigr].
\end{equation}

\subsection{Numerical illustration}

We compute $c_q(R,t; L_*)$ by numerically inverting the Laplace
transform in Eq.~(\ref{eq:V_inverse}) through the Bromwich integral
representation.  We evaluate the transform at equally spaced points on
a vertical line in the complex $q'$ plane.  This converts the Bromwich
integral into a Fourier sum, whose convergence is accelerated by Euler
averaging of its partial sums.  To remove the integrable short-time
singularity of $g_{\bq}(t)$ in the time convolution in
Eq.~(\ref{eq:switch}), we substitute $t-t'=u^2$, where $t'$ is the
integration time, and then apply standard quadrature.

\begin{figure*}
\includegraphics[width=0.49\columnwidth]{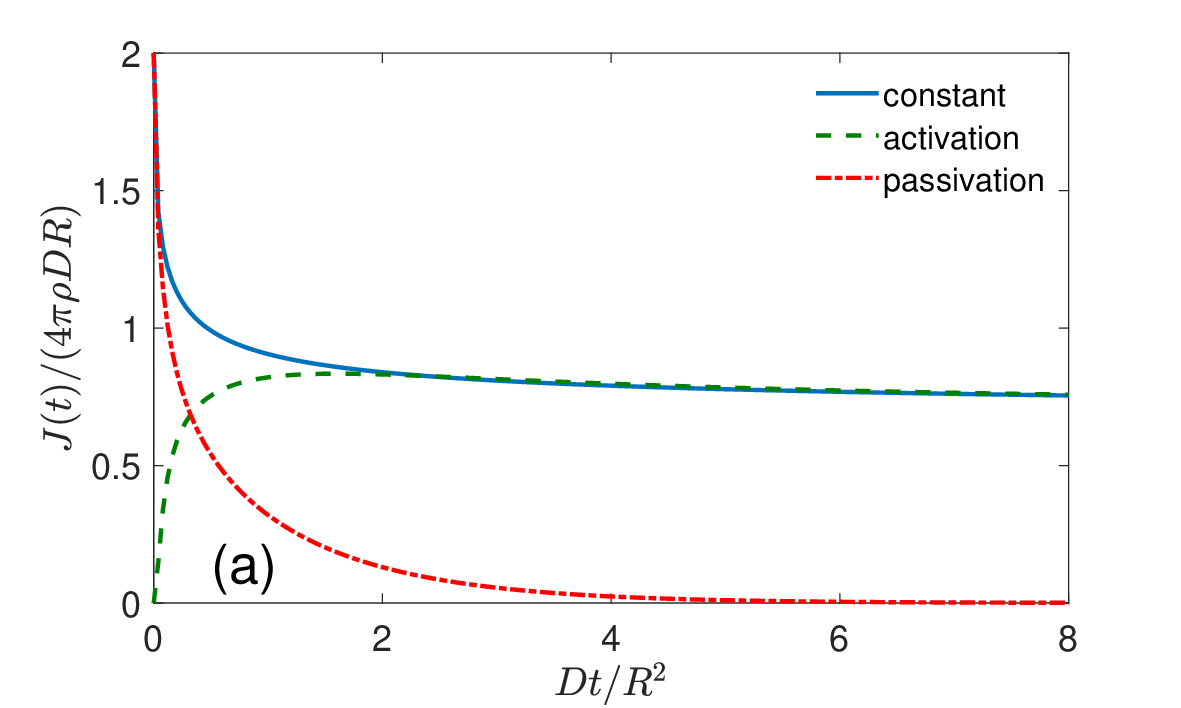} 
\includegraphics[width=0.49\columnwidth]{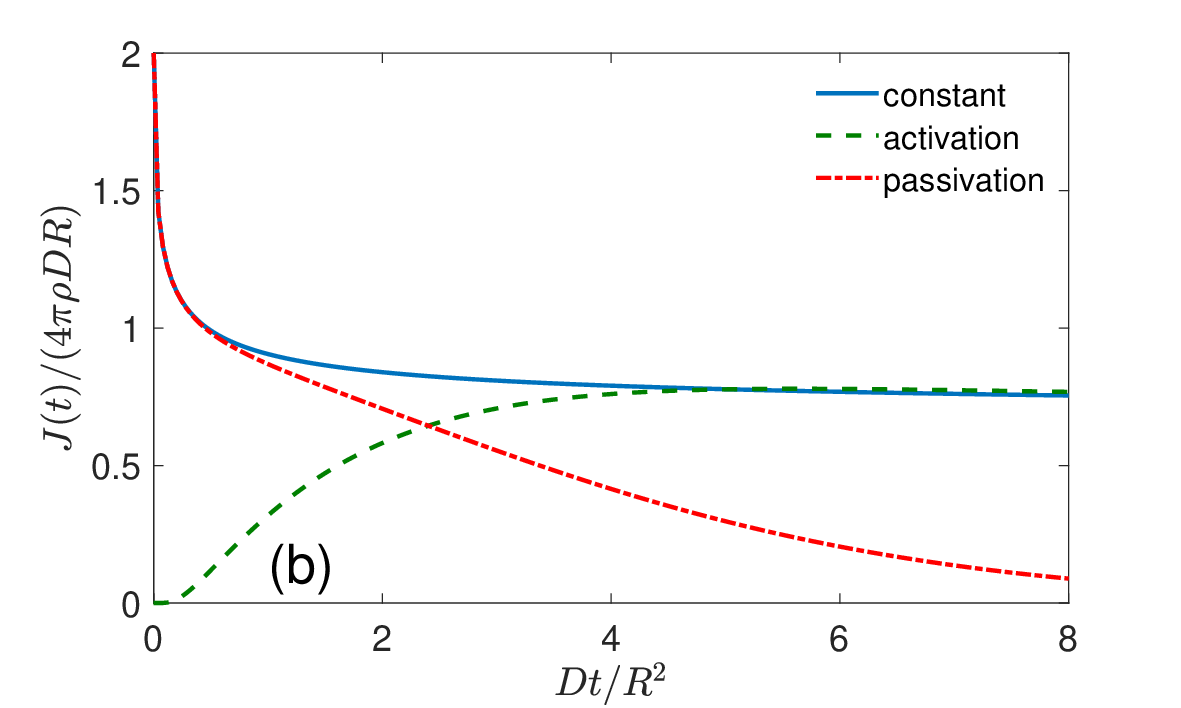} 
\caption{
Reaction flux onto a spherical surface of radius $R = 1$ in three
scenarios: (i) constant reactivity $qD$; (ii) activation $0\mapsto
qD$; and (iii) passivation $qD \mapsto 0$.  We used $D = 1$, $4\pi
\rho R^3 = 1$, $qR = 2$, and two thresholds: $L_*/R = 0.5$ {\bf (a)}
and $L_*/R = 2$ {\bf (b)}.  The threshold $L_*$ controls the time over
which the coupled flux deviates from the constant-reactivity
benchmark.  }
\label{fig:flux}
\end{figure*}

\begin{figure*}
\includegraphics[width=0.49\columnwidth]{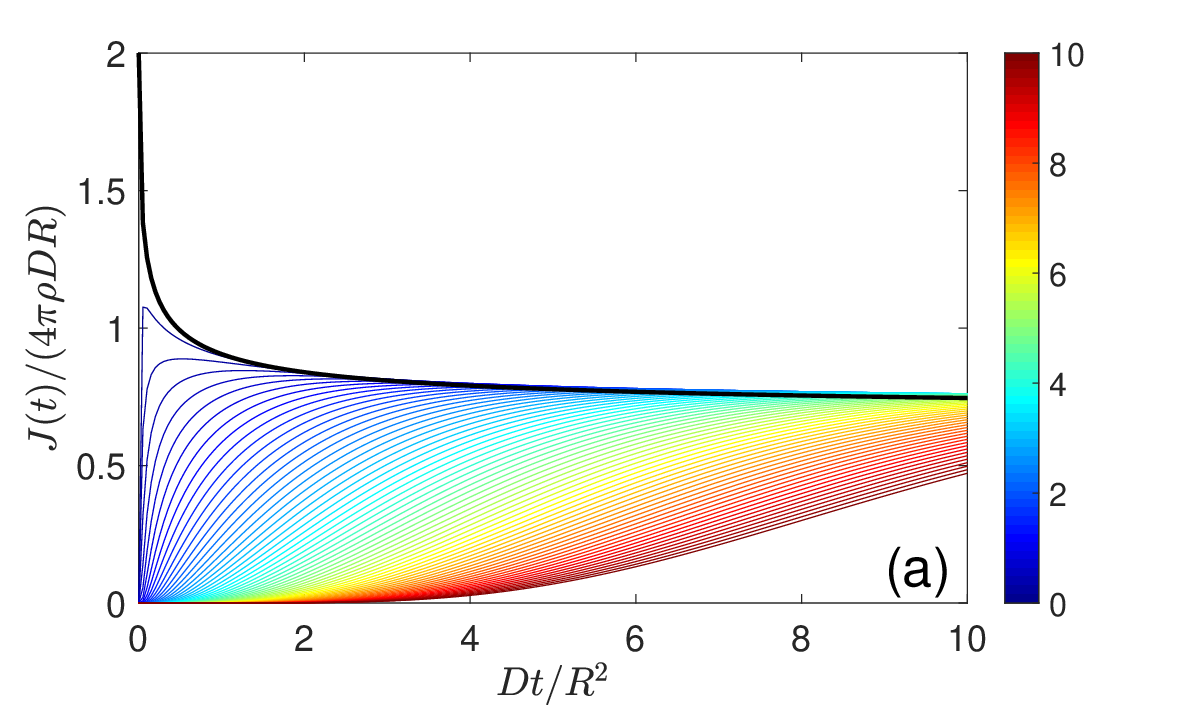} 
\includegraphics[width=0.49\columnwidth]{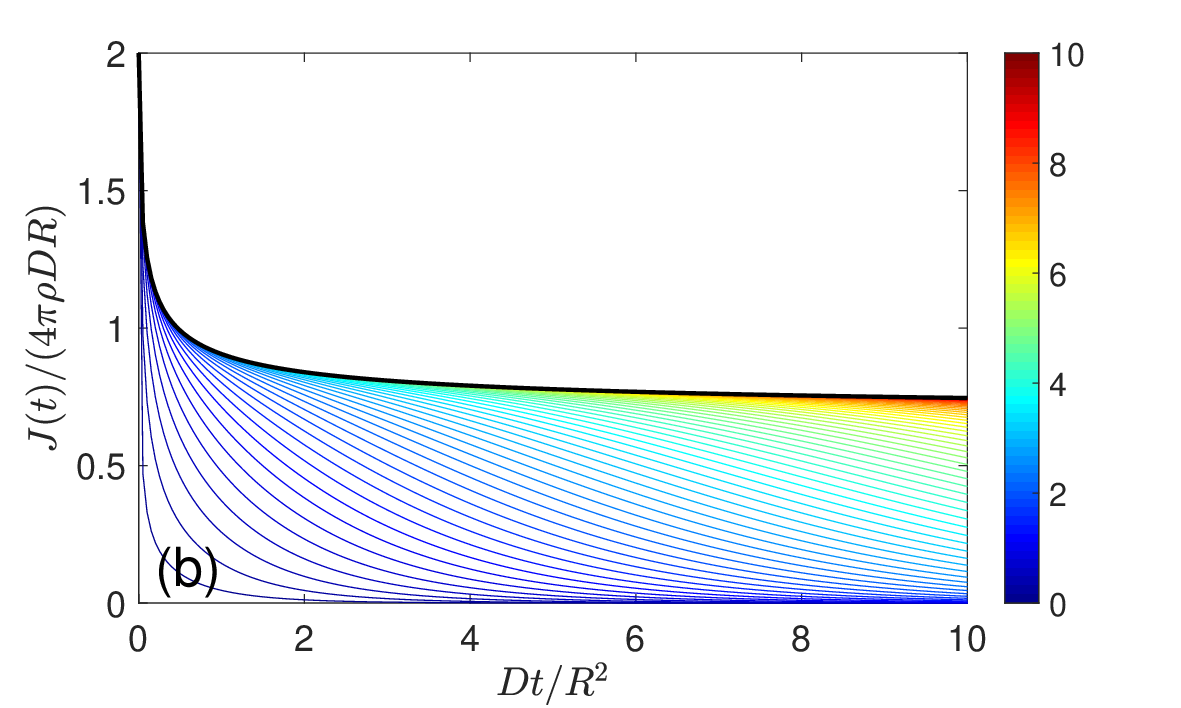} 
\caption{
The effect of the exposure threshold $L_*$ on the reaction flux onto a
spherical surface of radius $R = 1$ in two scenarios: {\bf (a)}
activation $0\mapsto qD$ and {\bf (b)} passivation $qD \mapsto 0$.  We
used $D = 1$, $4\pi \rho R^3 = 1$, $qR = 2$.  64 colored curves
correspond to 64 linearly spaced values of $L_*/R$ from $0$ (dark
blue) to $10$ (dark red).  The thick black line shows the
constant-reactivity benchmark $qD$ (it corresponds to $L_*=0$ for
activation and to the limit $L_*\to\infty$ for passivation). }
\label{fig:flux_Lstar}
\end{figure*}

Figure~\ref{fig:flux} compares the fluxes in three scenarios: constant
reactivity $qD$, activation to $qD$ after a fixed threshold $L_*$, and
passivation from $qD$ to $0$ after $L_*$.  While the switch is abrupt
in each random realization, the averaged curves are smooth because the
switching times fluctuate.  Delaying activation allows particles near
the sphere to contribute to the collective exposure before any is
removed.  The subsequent mean flux can then exceed the
constant-reactivity benchmark transiently.  For passivation,
increasing the threshold from $L_*/R = 0.5$ to $2$ raises the
normalized flux at $Dt/R^2 = 2$ from $0.130$ to $0.707$, compared with
$0.839$ for the constant law.  Figure \ref{fig:flux_Lstar} further
illustrates this effect for a range of exposure thresholds $L_*$.

\begin{figure*}
\includegraphics[width=0.49\columnwidth]{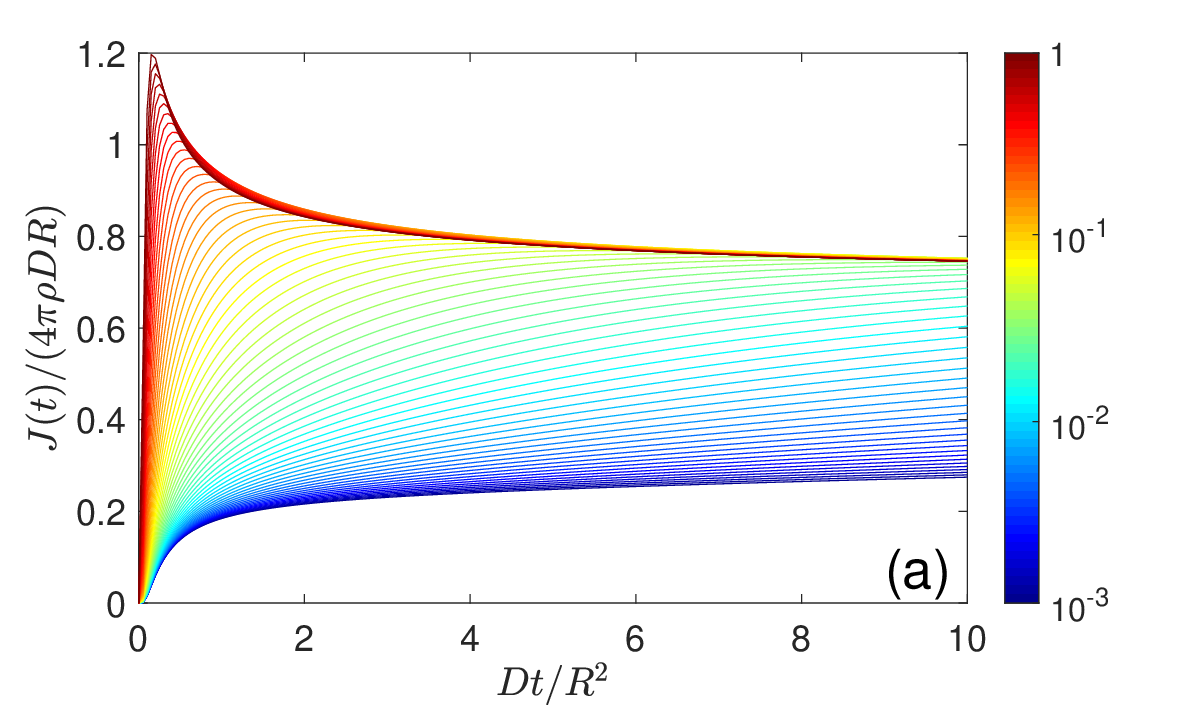} 
\includegraphics[width=0.49\columnwidth]{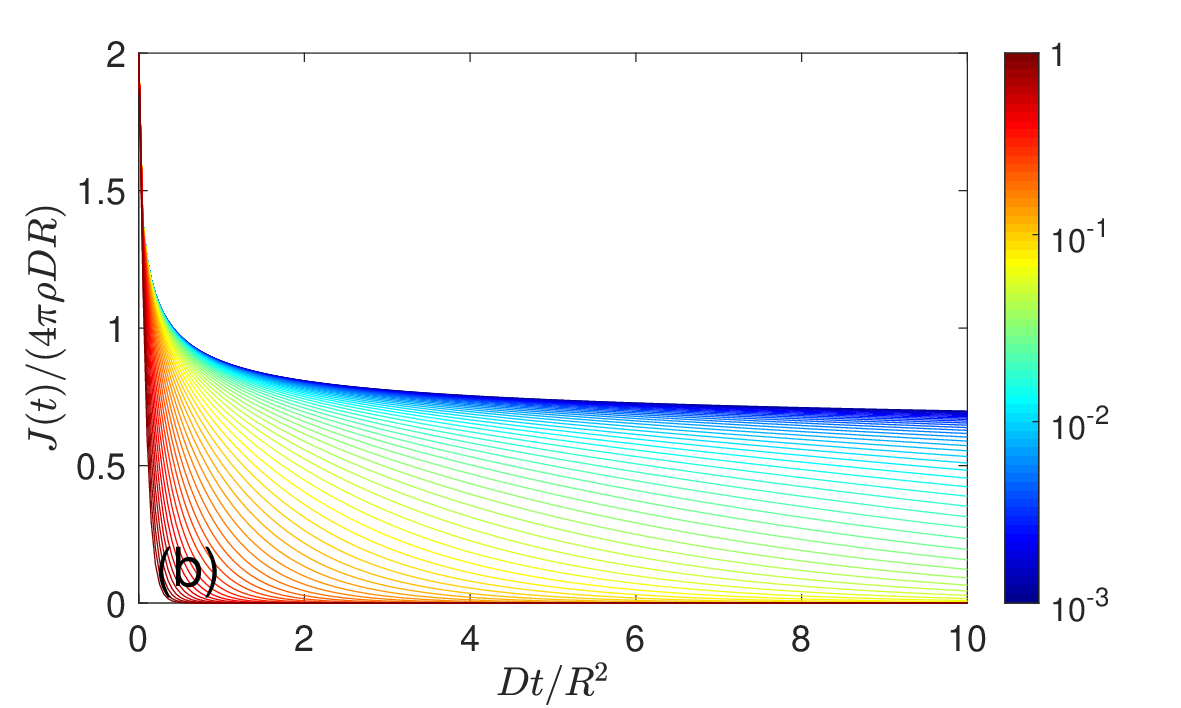} 
\caption{
The effect of the particle density $\rho$ on the reaction flux onto a
spherical surface of radius $R = 1$ in two scenarios: {\bf (a)}
activation $0\mapsto qD$ and {\bf (b)} passivation $qD \mapsto 0$.  We
used $D = 1$, $L_*/R = 1$, $qR = 2$.  64 colored curves correspond to
64 logarithmically spaced values of $\rho$ from $10^{-3}$ (dark blue)
to $1$ (dark red). }
\label{fig:flux_rho}
\end{figure*}

The remarkable feature of surface reactivity coupling is a nonlinear
dependence of the flux on the particle density $\rho$.  We illustrate
this effect on Fig. \ref{fig:flux_rho} that presents the reaction flux
$J(t)$, which is rescaled by the steady-state Smoluchowski flux $4\pi
\rho DR$ onto a perfectly absorbing sphere of radius $R$.  In the
constant-reactivity scenario, this rescaling fully removes the
dependence on $\rho$.  In turn, we clearly observe the nonlinear
effect for both activation and passivation.  In the activation
scenario [panel (a)], increasing the bath density $\rho$ results in
more frequent encounters with the surface that increase the collective
exposure and thus lead to earlier activation.  Moreover, higher
density produces a significant transient peak at short times.  This
peak depends on the timing of activation relative to the development
of a depletion layer.  At high density, the surface switches on early
in most realizations, so the initially high fluxes after activation
reinforce one another in the average.  The flux then falls as reaction
events deplete the near-surface bath.  At low density, activation is
spread over a longer period.  Newly activated realizations continue to
add to the mean flux while the flux in earlier ones declines, and no
peak is visible over the time range shown.
For passivation [panel (b)], the normalized flux falls earlier as the
bath density increases.  More particles contribute to the collective
exposure, so the surface reaches the passivation threshold sooner.
Since the mean terminal uptake is $qL_*$ for every $\rho>0$,
increasing the density shifts reactions to earlier times while leaving
their mean terminal number unchanged.

\section{Conclusions}
\label{sec:conclusion}

A reactive surface can couple diffusing particles without direct
interactions between them.  In our model, every encounter with the
reactive patch contributes to a collective shared exposure, given by
the sum of the boundary local times accumulated before reaction.  A
particle that reacts leaves the population, but its past contribution
to the exposure still affects the reactivity experienced by the
survivors.  The integrated reactivity determines the statistics of the
reaction count in the exposure variable, while diffusion and particle
removal determine how that exposure grows in physical time.  This
separation yields an exact recursion for the reaction flux $J_N(t)$
from $N$ particles in terms of single-particle encounter propagators.

At large $N$, the effect of this coupling depends on how the
large-population limit is taken.  In a bounded domain, a reactivity
that depends on the exposure per initial particle yields a
deterministic mean-field description in which the surviving density
and the surface reactivity evolve together.  The rescaled
exposure-dependent reactivity $\widehat{\kappa}(L)$ determines the
long-time behavior of the whole population.  For instance, if the
integrated reactivity $\widehat{\K}(\infty)$ is below $1$, a positive
fraction of the particles can survive indefinitely despite repeated
returns to the surface.  When uptake is complete, the flux can exhibit
a power-law decay if the reactivity vanishes, or an exponential decay
at a rate set by the principal Robin eigenvalue if the reactivity
tends to a positive value.  The exact terminal-count distribution also
quantifies the finite-population correction.  The deficit in the mean
reacted fraction is of order $N^{-1/2}$ at the critical value
$\widehat{\K}(\infty) = 1$ and is exponentially small for fixed
positive $\widehat{\K}(\infty)$ away from this critical value.  In an
exterior domain at fixed particle density, the exposure remains random
even in the thermodynamic limit.  Nevertheless, when the integrated
reactivity $\K(\infty)$ is finite, the total number of reactions has a
Poisson distribution with mean $\K(\infty)$.  The geometry and bath
density affect when those reactions occur, while the integrated
reactivity fixes their total number in distribution.

The one-switch reactivity model illuminates how the coupling shapes
the transient flux for exterior domains.  When the reactivity changes
at a prescribed exposure, we obtained an exact closed-form
representation of the reaction flux in terms of the single-particle
heat kernel.  For a spherical obstacle, the explicit form of this
kernel facilitates the analysis of the reaction flux.  Delayed
activation can transiently raise the mean flux above that of a surface
with the same final reactivity active from the start.  In the
initially reflecting stage, particles encounter the surface without
being removed, so the bath is less depleted when activation occurs.
Conversely, a switch to zero reactivity arrests uptake at a finite
random count, even in an infinite bath.

An exposure-dependent reactivity may provide a coarse-grained
description of interfaces whose activity changes as they encounter
solutes.  Possible examples include catalytic grains that become
passivated during exposure and ligand-binding membranes whose binding
activity changes during repeated contact with ligands.  In such
systems, varying the initial solute density or the supply of solute
offers a way to probe the feedback: changing the delivery of particles
changes how rapidly the interface accumulates exposure and therefore
when its reaction flux changes.  Comparing the transient flux with the
total uptake could help distinguish changes in the transport of
particles to the interface from changes in the reactivity of the
interface itself.

\section*{Acknowledgements}

The author used OpenAI's ChatGPT (GPT-6.2) during the preparation of
this manuscript to assist with language editing, verification of
analytical derivations, and numerical simulations.  The author assumes
full responsibility for all scientific content.

\appendix
\section{Constant reactivity}
\label{sec:Aconstant}

In this Appendix, we illustrate how the general recursion relation
(\ref{eq:recursion2}) leads to the additive fluxes in
Eq. (\ref{eq:J_additive}) for a constant reactivity $\kappa(L) = qD >
0$, for which $\K(L) = qL$.  We will treat separately the two terms in
Eq. (\ref{eq:recursion2}) that we denote $I_1$ and $I_2$.

First, let us consider the simpler term $I_1$.  Denoting the integral
over spatial variables as
\begin{equation*}
q_{m,i}(L,t|\x) = \int\limits_{\Omega^{m-1}}\dd \bar{\y}_i\, \int\limits_{\Gamma} \dd y_i \, P_{m}(\y,L ,t |\x,L_0,t_0) ,
\end{equation*}
we get
\begin{align*}
q_{m,i}(L,t|\x) &= \int\limits_0^\infty d\ell_1 \cdots \int\limits_0^\infty d\ell_m  \frac{U(\ell_i,t|x_i)}{D} 
\prod\limits_{j\ne i} \rho(\ell_j,t|x_j) \delta(\ell_1 + \cdots + \ell_m -L) ,
\end{align*}
where $U(\ell,t|x)$ was defined in Eq. (\ref{eq:U_def}), and
\begin{equation}
\rho(\ell_j,t|x_j) = \int\limits_{\Omega} dy_j \, P(y_j,\ell_j,t|x_j)
\end{equation}
is the probability density of the boundary local time $\ell_j(t)$.
Alternatively, the function $q_{m,i}$ can be written as
\begin{equation}
q_{m,i}(L,t|\x) = \L^{-1}_{q\to L} \left\{-\frac{\partial_t S_q(t|x_i)}{qD} \prod\limits_{j\ne i}^m S_q(t|x_j) \right\} ,
\end{equation}
where the survival probability $S_q(t|x_j)$ was defined in
Eq. (\ref{eq:Sq_def}).
In particular, we have
\begin{equation}
D \sum\limits_{i=1}^m q_{m,i}(L,t|\x) = - \partial_t \L^{-1}_{q\to L} \left\{\frac{1}{q} \prod\limits_{j=1}^m S_q(t|x_j) \right\} .
\end{equation}
Here, the inverse Laplace transform of $q^{-1}\prod_j S_q(t| x_j)$ is
the probability that the sum of the boundary local times is below $L$.
Thus $D\sum_i q_{m,i}(L,t|\x)$ is the density of the time at which the
collective exposure of the reflected population first crosses a
threshold $L > 0$.  Substituting this representation into the first
term in Eq. (\ref{eq:recursion2}) with constant reactivity, we get
\begin{align*}
I_1 & = \int\limits_0^\infty dL \, q \, e^{-qL} \left(- \partial_t \L^{-1}_{q\to L} 
\left\{\frac{1}{q} \prod\limits_{j=1}^m S_q(t|x_j) \right\}\right) 
 = -\partial_t \prod\limits_{j=1}^m S_q(t|x_j) .
\end{align*} 

Consider now the second term $I_2$.  Since the reaction is controlled
only by the exposure increment $L$, it is easy to check that the flux
$\J_m(t|\x,L_0,t_0)$ does not depend on $L_0$.  As a consequence, the
second term reads
\begin{equation*}
\fl
I_2 = \sum\limits_{i=1}^m \int\limits_0^t dt' \, \kappa \left(-\frac{\partial_{t'} S_q(t'|x_i)}{qD} \right)
\int\limits_{\Omega^{m-1}} d\bar{\y}_i \, \left(\prod\limits_{j\ne i} G_q(y_j,t'|x_j)\right) 
 \J_{m-1}(t-t' |\bar{\y}_i, 0,t_0+t').
\end{equation*}

We proceed by induction.  As discussed in Sec. \ref{sec:general}, the
flux for $m=1$ is $\J_1(t|x_1,L_0,t_0) = J_q(t|x_1)$.  Assume that the
flux is additive for $m-1$ particles:
\begin{equation*}
\J_{m-1}(t-t' |\bar{\y}_i, 0,t_0+t') = \sum\limits_{k\ne i} J_q(t-t'|y_k).
\end{equation*}
The semigroup property of the Robin heat kernel gives for any $t' \in
(0,t)$:
\begin{align*}
 \int\limits_{\Omega} dy \, G_q(y,t'|x) \, J_q(t-t'|y) 
& = \int\limits_{\Omega} dy \, G_q(y,t'|x) \, qD \int\limits_{\Gamma} dy' \, G_q(y',t-t'|y) \\
& = qD \int\limits_{\Gamma} dy' \, G_q(y',t|x) = J_q(t|x).
\end{align*}
Now, we can simplify the second term:
\begin{align*}
I_2 = & \sum\limits_{i=1}^m \int\limits_0^t dt' \,J_q(t'|x_i) \sum\limits_{k\ne i}
J_q(t|x_k) \prod\limits_{j\ne i,k} S_q(t'|x_j) \\
& = \sum\limits_{k=1}^m J_q(t|x_k) \int\limits_0^t dt' \sum\limits_{i\ne k} \,J_q(t'|x_i) 
\prod\limits_{j\ne i,k} S_q(t'|x_j) \\
& = \sum\limits_{k=1}^m J_q(t|x_k) \int\limits_0^t dt' \left(-\partial_{t'} \prod\limits_{j\ne k} S_q(t'|x_j)\right) \\
& = \sum\limits_{k=1}^m J_q(t|x_k) \left(1 - \prod\limits_{j\ne k} S_q(t|x_j)\right) \\
& = \sum\limits_{k=1}^m J_q(t|x_k) + \partial_t \left(\prod\limits_{j=1}^m S_q(t|x_j)\right).
\end{align*}
Combining this second term with the first one, one recovers
\begin{equation}
\J_m(t|\x,L_0,t_0) = \sum\limits_{k=1}^m J_q(t|x_k),
\end{equation}
as expected: the total flux from $m$ particles is the additive sum of
fluxes from each particle.  This completes the induction argument.

\end{document}